\documentclass[journal]{IEEEtran}

\usepackage{amsmath,amssymb,amsfonts}
\usepackage{algorithmic}
\usepackage{graphicx}
\usepackage{textcomp}
\usepackage{xcolor}
\usepackage{cite}
\usepackage{booktabs}
\usepackage{bm}
\usepackage{hyperref}

\newtheorem{proposition}{Proposition}
\newtheorem{lemma}{Lemma}

\newcommand{\E}{\mathbb{E}}
\newcommand{\R}{\mathbb{R}}
\newcommand{\ind}{\mathbf{1}}
\newcommand{\T}{\mathsf{T}}

\newcommand{\bx}{\mathbf{x}}
\newcommand{\bb}{\mathbf{b}}
\newcommand{\bc}{\mathbf{c}}
\newcommand{\be}{\mathbf{e}}
\newcommand{\br}{\mathbf{r}}
\newcommand{\bt}{\mathbf{t}}
\newcommand{\bs}{\mathbf{s}}

\newcommand{\by}{\mathbf{y}}
\newcommand{\bz}{\mathbf{z}}

\newcommand{\bI}{\mathbf{I}}
\newcommand{\bJ}{\mathbf{J}}
\newcommand{\bC}{\mathbf{C}}

\newcommand{\bmu}{\bm{\mu}}
\newcommand{\beps}{\bm{\epsilon}}

\newcommand{\shat}{\hat{\bs}}
\newcommand{\Trao}{T_{\mathrm{R}}}
\newcommand{\Tglrt}{T_{\mathrm{G}}}
\newcommand{\PD}{P_{\mathrm{D}}}
\newcommand{\PF}{P_{\mathrm{FA}}}
\newcommand{\Normal}{\mathcal{N}}
\newcommand{\Reg}{\mathcal{R}}

\newcommand{\Var}{\operatorname{Var}}

\newcommand{\sd}{\operatorname{sd}}

\begin{document}

\title{Target Detection using Denoising Score Matching}

\author{Shir Schneorson and Ami Wiesel%
\thanks{The authors are with The Hebrew University of Jerusalem, Israel.}%
\thanks{This research was partially supported by the Israel Science Foundation (ISF) under grant 2963/25 and by the Planning and Budgeting Committee (VATAT) of the Israel Council for Higher Education. Initial results of this work were presented in IEEE MLSP-2026 \cite{mlsp2026}. The authors thank Michael Pirogovsky for initiating this line of work.}}

\markboth{IEEE Transactions on Signal Processing}%
{From Diffusion Models to Score Tests: Target Detection under General Background Distributions}

\maketitle

\begin{abstract}
Target detection under general background distributions requires expressive statistical models and detection rules suited to the target regime of interest. Learning a background model independently of the detection rule enables its reuse across target signatures and statistical tests. Diffusion-based score models provide an appealing framework for this separation: denoising score matching flexibly estimates the scores of general background distributions for use in classical detectors. We focus on the one-sided Rao test for additive targets, which depends directly on the score, and bound its local detection regret in terms of directional score error. A score-integrated generalized likelihood ratio test (GLRT) on the same background model separates the effects of background estimation from those of the detection rule. Despite its local optimality, the exact Rao test can lose power at larger amplitudes. We investigate spatial context mixing as a mechanism underlying this behavior and demonstrate how conditioning on neighboring observations can mitigate it. We further show that the smoothing level, beyond regularizing score estimation, tunes the test to a target amplitude, at which it becomes most powerful for a class of conditionally Gaussian backgrounds, and propose a tuning rule applied prior to detection. The resulting hyperspectral background model, DARTS, estimates conditional scores through denoising score matching with a blind-spot convolutional encoder. At the selected level, its Rao test generally outperforms its GLRT for weaker targets at substantially lower evaluation cost and attains the highest detection probability on three of four scenes with real or implanted targets, while remaining competitive on the fourth. Code and further details are available in our \href{https://github.com/shir-schneorson/DARTS}{GitHub repository}.
\end{abstract}


\section{Introduction}
Detecting a known target signature against a background is a classical problem in statistical signal processing, with applications in radar~\cite{kelly1986} and hyperspectral imaging~\cite{manolakis2002}. Model-based detection separates the background model from the detection rule, allowing the same model to support different target signatures and tests. Gaussian models yield efficient adaptive detectors, such as the adaptive matched filter (AMF)~\cite{robey1992}, with constant false-alarm rate properties under appropriate assumptions~\cite{kelly1986,kraut1999}. However, their limited expressiveness may not capture the heavy tails and multiple modes of hyperspectral backgrounds~\cite{manolakis2001,acito2007} or the heavy tails and heterogeneity of radar clutter~\cite{conte1995}. Compound-Gaussian, elliptical, and mixture models offer greater flexibility~\cite{conte1995,acito2007,gmmlevin}, but can be difficult to estimate from a single scene.

Learned detectors can accommodate diverse background distributions~\cite{tsttd,htdmamba}, but learning the detection rule directly does not necessarily keep the background model separate from the rule. An alternative is to learn a reusable background representation and incorporate it into a statistically motivated test~\cite{lrao,diskin2024}. Diffusion-based score models are well suited to this approach. Denoising score matching (DSM)~\cite{vincent2011,song2019}, a central component of diffusion models~\cite{ho2020,song2021sde}, uses flexible neural networks to estimate the gradient of a smoothed background log-density. The learned score can be evaluated along any target signature and used directly in score tests or integrated to obtain likelihood ratios, allowing the detection rule to change while the background model remains fixed.

The one-sided Rao test is a natural match for such a model: it is locally most powerful (LMP) for a weak additive target of known signature~\cite{rao1948,capon1961}, depends on the background only through its score, and requires a single score evaluation per pixel. To assess the effect of using a learned score, we bound the resulting loss in local detection power by the score error along the target signature, linking the score-matching objective to detection performance. Beyond this local test, the same model supports a plug-in generalized likelihood ratio test (GLRT) that integrates the score over candidate amplitudes. Using a shared background model allows us to compare the two tests and isolate the effect of the detection rule.

Local optimality, however, concerns vanishing target amplitudes: even with the exact background density, the Rao test can lose power as amplitude increases. We attribute this behavior to mixing spatial contexts in a single background distribution and address it by conditioning the score on neighboring observations. Beyond regularization, the smoothing level determines the target amplitude for which the test is designed. At a matched smoothing level, the smoothed Rao test approaches the most powerful test for that amplitude. Smoothing thus extends the usefulness of a locally optimal test to nonzero amplitudes without the amplitude search required by the GLRT. These observations motivate DARTS, a conditional DSM model with a blind-spot convolutional encoder and a rule for selecting the smoothing level from the unlabeled scene before detection.

Our main contributions are:
\begin{itemize}
\item We connect score estimation to detection performance by bounding the local regret of the plug-in Rao test in terms of directional score error, separating estimation error from smoothing bias (Section~\ref{sec:score-fit}).

\item We identify spatial context mixing as a possible cause of power loss at nonzero amplitudes and develop a conditional score model to address it.

\item We show that smoothing tunes the Rao test to a target amplitude and decompose its regret relative to the most powerful test at that amplitude. The regret vanishes for a class of conditionally Gaussian backgrounds. We also propose a rule for selecting the smoothing level from the unlabeled scene before detection (Sections~\ref{sec:finite-amplitude}, \ref{sec:conditioning}, and~\ref{sec:sigma}).

\item We evaluate DARTS on four hyperspectral scenes with real or implanted targets. Among the compared methods, it achieves the highest detection probability at low false-alarm rates on three scenes. At the selected smoothing level, its Rao test outperforms the plug-in GLRT for weaker targets and performs similarly otherwise, at substantially lower evaluation cost (Section~\ref{sec:experiments}).
\end{itemize}

\section{Related Work}\label{sec:related}
We review three lines of work relevant to our approach: adaptive detection based on background models, background score learning, and spatially informed hyperspectral detection. Throughout, we distinguish methods that learn the detection rule directly from those that learn a reusable background representation.

\subsection{From Explicit Models to Learned Detectors}
Classical adaptive detection combines an explicit background model with a statistically defined test. Gaussian models yield tractable detectors, including Kelly's GLRT~\cite{kelly1986} and the AMF~\cite{robey1992}, but may not adequately capture the heavy tails and multiple populations found in hyperspectral backgrounds~\cite{acito2007,marden2003}. Elliptical and mixture models offer greater expressiveness~\cite{acito2007}, at the cost of more involved estimation and detection procedures. For example, Levin et al.~\cite{gmmlevin} ease the fitting of high-dimensional Gaussian mixtures through products of lower-dimensional models, then estimate target amplitude to evaluate the GLRT. Thus, extending the background model requires considering both its statistical adequacy and the computation required by the resulting test.

Neural detectors offer an alternative by learning a decision function or a representation for target comparison. Early methods approximate Neyman--Pearson detection from labeled examples~\cite{gandhi1997,jarabo2009}, while hyperspectral methods employ triplet networks~\cite{tsttd,csttd} or contrastive learning with state-space models~\cite{htdmamba}. At inference, these methods evaluate a learned mapping without explicitly optimizing target amplitude. Their applicability nevertheless depends on the training formulation. TSTTD constructs training examples from a specified target spectrum~\cite{tsttd}, whereas HTD-Mamba learns self-supervised representations and identifies augmentation-induced training--test mismatch as a limitation of earlier methods~\cite{htdmamba}. Although such representations can support comparisons with different signatures, they do not by themselves provide the background quantities required by other statistical tests. Learning the background separately offers a way to retain this flexibility in the detection rule.

\subsection{Learned Backgrounds and the Limits of Local Detection}
Background-only learning combines data-driven estimation with a separately specified detector. Self-supervised covariance estimation, for example, predicts local background statistics for use in downstream detection tasks~\cite{diskin2024}. Covariance alone, however, does not characterize a general non-Gaussian distribution. For weak additive targets, the background score provides a more general representation: it determines the locally optimal statistic without requiring an explicit density estimate~\cite{capon1961}. LRao exploits this structure by learning a nonlinear transformation from noise-only observations through a linear Fisher information objective, whose optima include invertible affine transformations of the score~\cite{lrao}.

The resulting optimality guarantees concern the local regime. LRao is formulated through local parameter testing for weak-signal detection~\cite{lrao}, and locally optimal detectors need not remain near-optimal as amplitude increases~\cite{spaulding1985}. Thus, even an accurately learned background does not establish the suitability of the detection rule at larger amplitudes. Estimation raises a separate question: which background errors affect detection performance? Bounds relating covariance error to normalized signal-to-noise ratio (SNR) loss address this question for linear detectors~\cite{busbib2027}, but do not directly characterize nonlinear tests based on learned scores. These two issues motivate examining both score estimation and the behavior of the resulting test beyond the local regime. Prior work on noise-enhanced detection and spatial background modeling provides two relevant directions.

\subsection{Noise, Spatial Context, and Denoising Score Matching}
Adding noise can improve certain suboptimal detectors~\cite{kay2000,chen2007sr}, including mistuned locally optimal detectors~\cite{zozor2003}. These results show that the effect of noise depends on the detection rule, not only on the SNR. Although they concern noise added to observations, they also motivate investigating whether smoothing the background model can improve a locally designed test at nonzero amplitudes.

Spatial context addresses a different limitation: a scene-wide distribution combines local background populations that neighboring observations may help distinguish. Modeling homogeneous regions separately can improve the statistical description of hyperspectral data~\cite{marden2003}. Local detectors exploit this structure through neighborhood-based background estimation~\cite{stein2002,molero2013}, while self-supervised methods learn to predict local covariance from surrounding observations~\cite{diskin2024}. Blind-spot networks extend the use of context through flexible neural architectures that exclude the center pixel from its own predictive neighborhood~\cite{krull2019,laine2019}. Together, these approaches motivate learning a spatially conditioned background score and examining its effect on detection.

DSM provides a framework in which smoothing and flexible score estimation can be studied jointly. Its denoising objective estimates the score of a Gaussian-smoothed density~\cite{vincent2011}, and training across noise levels yields a family of scores within one neural model~\cite{song2019}. This flexibility does not eliminate statistical limitations: score matching can be less efficient than maximum likelihood~\cite{koehler2023}, and score-based objectives can be insensitive to the relative weights of separated components~\cite{wenliang2021,ouyang2026}. Applications to hyperspectral anomaly detection, including ScoreAD~\cite{scoread} and R2VD~\cite{r2vd}, demonstrate the utility of learned scores, but use detection statistics designed for anomalies rather than an additive target of known signature.

Building on our DSM-based detector~\cite{mlsp2026}, DARTS learns a background score across smoothing levels, conditioned on spatial context through a blind-spot encoder. Using the same model in a Rao test and a plug-in GLRT allows us to distinguish the effect of the detection rule from that of the learned background. We examine how directional score error affects local detection power, whether spatial conditioning mitigates finite-amplitude failures, and how smoothing can adapt the Rao test to a target amplitude. Here, smoothing modifies the background model used by the test; no noise is added to the test observation.

\section{Problem Formulation}\label{sec:formulation}

\subsection{Signal Model}
We consider the detection of a target with known signature $\bt\in\R^B$ in a $B$-dimensional observation $\bx$, such as the spectrum of a hyperspectral pixel. Under the null hypothesis, $\bx=\bb$ is background drawn from an unknown density $p_0$. Under the alternative, the target adds to the background with unknown amplitude $\theta>0$:
\begin{equation}\label{eq:additive}
  \bx=\bb+\theta\bt,\qquad \bb\sim p_0 .
\end{equation}
The observation has density $p_\theta(\bx)=p_0(\bx-\theta\bt)$, and we test
\begin{equation}\label{eq:hypotheses}
  H_0:\ \theta=0\qquad\text{versus}\qquad H_1:\ \theta>0.
\end{equation}
All the detectors below depend on the background through its score,
\begin{equation}\label{eq:score}
  \bs(\bx)=\nabla_{\bx}\log p_0(\bx),
\end{equation}
which does not involve the normalizing constant of $p_0$. We assume throughout that
\begin{equation}\label{eq:assumptions}
\begin{split}
  &\text{(A1)}\ \ p_0 \text{ is continuously differentiable and positive on } \R^B,\\
  &\text{(A2)}\ \ \E_0\|\bs\|^2<\infty,
\end{split}
\end{equation}
where $\E_\theta$ and $\Var_\theta$ denote expectation and variance under $p_\theta$. A test is described by its decision rule $\phi(\bx)\in[0,1]$, the probability of deciding $H_1$ when $\bx$ is observed. Its false-alarm probability is $\E_0[\phi]$, and its detection probability at amplitude $\theta$ is $\PD(\theta)=\E_\theta[\phi]$. All the tests below compare a statistic $T(\bx)$ with a threshold $\kappa$, so their decision rule is\footnote{If the distribution of $T$ under $H_0$ has positive probability mass at the threshold, randomizing the decision there attains $\PF$ exactly.}
\begin{equation}\label{eq:rule}
  \phi_T(\bx)=\ind\{T(\bx)>\kappa\},
\end{equation}
with $\kappa$ set so that $\E_0[\phi_T]=\PF$, a prescribed false-alarm probability.

\subsection{Locally Most Powerful Test}\label{sec:lmp}
For weak targets, the natural figure of merit is the slope of the detection probability at zero amplitude, since $\PD(\theta)=\PF+\theta\,\PD'(0)+o(\theta)$. Under (A1)--(A2), the family $p_\theta$ is differentiable in quadratic mean~\cite[Lemma~7.6]{vandervaart1998}, so that, for every decision rule $\phi$,
\begin{equation}\label{eq:slope}
  \PD'(0)
  =\int\phi(\bx)\,\frac{\partial p_\theta(\bx)}{\partial\theta}\Big|_{\theta=0}\,d\bx
  =\E_0[\phi\,U],
\end{equation}
where $U$ is the score with respect to the amplitude, or \emph{amplitude score},
\begin{equation}\label{eq:U}
  U(\bx)=\frac{\partial}{\partial\theta}\log p_0(\bx-\theta\bt)\Big|_{\theta=0}=-\bt^\T\bs(\bx).
\end{equation}

The locally most powerful (LMP) test maximizes the slope among all decision rules with false-alarm probability $\PF$~\cite{rao1948,capon1961}. By \eqref{eq:slope}, it maximizes $\E_0[\phi\,U]$ subject to $\E_0[\phi]=\PF$, and by the generalized Neyman--Pearson lemma~\cite[Sec.~3.6]{lehmann2005} the maximizer thresholds $U$. Its decision rule and slope are
\begin{equation}\label{eq:lmp}
  \phi^\star=\phi_U,\qquad S^\star=\E_0[\phi^\star U].
\end{equation}
Since $\E_0[U]=0$ and $\Var_0[U]=\bt^\T\bJ\bt$, where $\bJ=\E_0[\bs\bs^\T]$ is the Fisher information matrix, standardizing $U$ gives the one-sided Rao statistic
\begin{equation}\label{eq:rao}
  \Trao(\bx)=\frac{-\bt^\T\bs(\bx)}{\sqrt{\bt^\T\bJ\,\bt}} .
\end{equation}
A positive scaling does not change the test, so the Rao test is LMP. For any decision rule $\phi$ with false-alarm probability $\PF$, we measure the slope it gives up relative to the LMP test by its local detection regret, or \emph{local regret},
\begin{equation}\label{eq:regret}
  \Reg(\phi)=S^\star-\E_0[\phi\,U]\ge0 .
\end{equation}
The Rao test has zero local regret and needs the score only at the observation, which makes a learned score its natural input.

\subsection{Likelihood Ratio Tests}\label{sec:lrt}
Integrating the score along the signature gives the log-likelihood ratio of amplitude $\theta$,
\begin{equation}\label{eq:llr}
\begin{split}
  \ell(\theta;\bx)&=\log\frac{p_\theta(\bx)}{p_0(\bx)}=\log p_0(\bx-\theta\bt)-\log p_0(\bx)\\
  &=-\int_0^\theta\bt^\T\bs(\bx-u\bt)\,du .
\end{split}
\end{equation}
For a known amplitude, thresholding $\ell(\theta;\bx)$ gives the most powerful test, by the Neyman--Pearson lemma~\cite{lehmann2005}. Since the amplitude is unknown, the GLRT maximizes over $[0,\theta_{\max}]$:
\begin{equation}\label{eq:glrt}
  \Tglrt(\bx)=2\max_{0\le\theta\le\theta_{\max}}\ell(\theta;\bx).
\end{equation}
Unlike the Rao test, these tests need the score along a segment that starts at $\bx$ and runs along $-\bt$. Except in special cases, such as the Gaussian backgrounds of Section~\ref{sec:loading}, the GLRT is not LMP, so even with the exact score its local regret is positive. Its strength lies at larger amplitudes, where the Rao test can lose power (Section~\ref{sec:spatial}). We use the GLRT as a reference test that shares the background model of the Rao test.
\section{Detection with a Learned Smoothed Score}\label{sec:score-fit}
We estimate background scores using denoising score matching (DSM)~\cite{vincent2011,song2019}, which learns the score of a Gaussian-smoothed distribution. We first relate score-estimation error to weak-target detection and then examine two distinct effects of smoothing: finite-sample regularization and changes in finite-amplitude detection power. Proofs are given in the supplementary material.

\subsection{Denoising Score Matching}\label{sec:dart}
The score can be learned by regression, without evaluating densities. We use DSM. Let $\by=\bz+\sigma\beps$, where $\bz\sim p_0$ and $\beps\sim\Normal(\mathbf 0,\bI)$ are independent and $\sigma>0$ is a noise level, also called the smoothing level. Then $\by$ has the smoothed density
\begin{equation}\label{eq:psigma}
  p_\sigma=p_0*\Normal(\mathbf 0,\sigma^2\bI),
\end{equation}
with score $\bs_\sigma=\nabla\log p_\sigma$. A network $\hat\beps(\by,\sigma)$ is trained to predict the noise by minimizing
\begin{equation}\label{eq:dsm-loss}
  \mathcal L_{\mathrm{DSM}}=\E\Bigl[w(\sigma)\,\bigl\|\hat\beps(\by,\sigma)-\beps\bigr\|^2\Bigr],
\end{equation}
where the expectation is over $\bz$, $\beps$, a randomly drawn level $\sigma$, and $w(\sigma)>0$ is a weight. At each level, the minimizer over all functions is the conditional mean $\E[\beps\mid\by]$, which Tweedie's formula~\cite{robbins1956,efron2011} relates to the smoothed score:
\begin{equation}\label{eq:tweedie}
  \bs_\sigma(\by)=-\frac1\sigma\,\E[\beps\mid\by].
\end{equation}
DSM therefore estimates $\bs_\sigma$ rather than $\bs$, through $\shat=-\hat\beps(\cdot,\sigma)/\sigma$.

The plug-in Rao test thresholds $-\bt^\T\shat(\bx)$, since the Fisher normalization does not change the test, and the plug-in GLRT integrates $\shat$ in \eqref{eq:llr}. When trained on target-free background data, a single model serves both tests and any target signature. If targets may contaminate the training scene, the signature-dependent screening of Section~\ref{sec:screening} limits this reuse.

\subsection{Score Error and Weak-Target Detection}\label{sec:bounds}
Let $\shat$ be any score estimate, not necessarily the gradient of a log-density. The plug-in Rao test is
\begin{equation}\label{eq:plugin-rao}
  \hat U(\bx)=-\bt^\T\shat(\bx),\qquad \hat\phi=\phi_{\hat U},
\end{equation}
with its threshold set under the true $p_0$, so that $\E_0[\hat\phi]=\PF$. We write $\Reg(\shat)=\Reg(\hat\phi)=S^\star-\E_0[\hat\phi\,U]$ for its local regret \eqref{eq:regret}. Calibrating $\hat\phi$ and $\phi^\star$ under $p_0$ separates the effect of the estimate on the ranking of observations from errors in setting the threshold.

\begin{lemma}[Score error bounds the local regret]\label{lem:regret}
Let $\shat$ be a score estimate with error $\be=\shat-\bs$, and define its mean-square error and that of its component along the signature,
\begin{equation}\label{eq:fisher-div}
  F(\shat)=\E_0\|\be\|^2,\qquad
  F_{\bt}(\shat)=\E_0\bigl[(\bt^\T\be)^2\bigr].
\end{equation}
If $F_{\bt}(\shat)<\infty$, then
\begin{equation}\label{eq:regret-bound}
\begin{split}
  \Reg(\shat)
  &\le\sqrt{2\PF}\,\sd_0\bigl[\bt^\T\be\bigr]\\
  &\le\sqrt{2\PF F_{\bt}(\shat)}
  \le\|\bt\|\sqrt{2\PF F(\shat)},
\end{split}
\end{equation}
where $\sd_0$ denotes the standard deviation under $H_0$.
\end{lemma}

Lemma~\ref{lem:regret} connects weak-target detection directly to directional score estimation error. This is distinct from the standard practice in statistical signal processing where we typically maximize log likelihoods and try to control the density estimation error via Kullback--Leibler (KL) divergence. KL does not generally control errors in the density's derivatives. Thus, score matching is particularly well aligned with the local detection objective.

\subsection{Smoothing Bias and Score Estimation}

In practice, DSM does not address the score directly but estimates the smoothed score. At level $\sigma$, writing $\be=(\shat-\bs_\sigma)+(\bs_\sigma-\bs)$, the triangle inequality for the standard deviation in \eqref{eq:regret-bound} gives
\begin{equation}\label{eq:split}
  \Reg(\shat)\le\sqrt{2\PF}\,\Bigl(\sd_0\bigl[\bt^\T(\shat-\bs_\sigma)\bigr]+\sd_0\bigl[\bt^\T(\bs_\sigma-\bs)\bigr]\Bigr).
\end{equation}
The first term measures score-estimation error. DSM targets this error using samples from the smoothed distribution $p_\sigma$, although its objective does not directly control the error under $p_0$ that appears in the bound. The second term measures smoothing bias relative to the original score. Recovering $\bs_\sigma$ from the noise prediction in \eqref{eq:tweedie} divides prediction error by $\sigma$, which can make very small noise levels numerically challenging. Common practice is therefore to use the smallest noise level which is still stable. In what follows, we show that this is not always the case and examine two ways in which positive smoothing can be beneficial.

\subsection{Smoothing as Regularization}\label{sec:loading}
The first benefit of smoothing concerns score estimation from finite data. For a Gaussian background, the score is affine and Rao reduces to a normalized matched filter, or to the AMF when the mean and covariance are estimated~\cite{robey1992}. More generally, consider an affine score estimate for any background,
\begin{equation}\label{eq:affine}
  \shat(\bx)=-\hat\bC^{-1}(\bx-\hat\bmu),
\end{equation}
with a positive definite matrix $\hat\bC$ and a vector $\hat\bmu$ as parameters. The plug-in statistic is $\hat U=-\bt^\T\shat$, and the plug-in log-likelihood ratio, $\theta\,\hat U(\bx)-\tfrac12\theta^2\,\bt^\T\hat\bC^{-1}\bt$, has a maximum over $\theta\ge0$ that increases with $\hat U$ for $\hat U>0$. The plug-in GLRT and the plug-in Rao test therefore have the same rejection region whenever the threshold on $\hat U$ is positive, as it is for small $\PF$; in particular, the exact Rao test and the GLRT coincide for a Gaussian background when $\PF<1/2$.

Now suppose that DSM at a fixed level $\sigma$ is applied to $n$ background samples with the affine model \eqref{eq:affine}, with the expectation over the injected noise in \eqref{eq:dsm-loss} taken exactly. Whatever the background distribution, the minimizer is
\begin{equation}\label{eq:loaded-score}
  \hat\bC=\hat\bC_n+\sigma^2\bI,\qquad \hat\bmu=\hat\bmu_n,
\end{equation}
where $\hat\bmu_n$ is the sample mean and $\hat\bC_n$ the sample covariance normalized by $n$. DSM at level $\sigma$ is thus score matching with the ridge penalty $\tfrac12\sigma^2\|\hat\bC^{-1}\|_F^2$, an instance of the equivalence between training with noise and Tikhonov regularization~\cite{bishop1995}. The plug-in Rao statistic and GLRT are then the AMF with diagonal loading $\sigma^2$, the classical remedy for a poorly estimated covariance~\cite{carlson1988}. Loading can also reduce score-estimation error, as shown next.

\begin{proposition}[Smoothing reduces the score error]\label{prop:loading}
Let $p_0$ satisfy (A1)--(A2) and have mean $\bmu$ and positive definite covariance $\bC$, and let $\shat_{\sigma,n}$ be given by \eqref{eq:loaded-score} for $n$ independent background samples, over which $\E$ denotes expectation.
\begin{enumerate}
\item[(a)] If $n\le B$, then $F(\shat_{\sigma,n})$ is finite for every $\sigma>0$ and diverges as $\sigma\to0$.
\item[(b)] If $p_0$ is Gaussian and $n\ge B+7$, then for all sufficiently small $\sigma>0$,
\[
  \E\bigl[F(\shat_{\sigma,n})\bigr]<\E\bigl[F(\shat_{0,n})\bigr] .
\]
\item[(c)] If instead $\shat_{\sigma,n}$ minimizes the same empirical DSM objective over all functions, then for every $n$, $F(\shat_{\sigma,n})$ is finite for every $\sigma>0$ and diverges as $\sigma\to0$.
\end{enumerate}
\end{proposition}

These results establish that positive smoothing can lower the score-estimation error and hence its upper bound on local regret in Lemma~\ref{lem:regret}. Parts~(a) and~(c) concern singular small-noise limits; part~(b) establishes an expected-error improvement even when the unsmoothed sample covariance is invertible. Part~(c) describes the unrestricted empirical minimizer for any fixed finite sample, not an inevitability for regularized neural networks. For these empirical estimators, the error approaches $\E_0\|\bs\|^2$ from below as $\sigma\to\infty$ (with leading correction $-2B/\sigma^2$), so its minimum occurs at a positive finite smoothing level.

\subsection{Smoothing for Finite-Amplitude Detection}\label{sec:finite-amplitude}

The second benefit holds even when the background is known exactly: the noise level tunes the Rao test to a target amplitude. A scalar Gaussian model whose variance changes across observations shows the mechanism; such variation is typical of heterogeneous scenes, in which the neighborhood identifies the local variance (Section~\ref{sec:spatial}). Let $\lambda>0$ be observed, with the same distribution under both hypotheses, and
\begin{equation}\label{eq:scalar-model}
H_0:\ x\mid\lambda\sim\mathcal N(0,\lambda),\qquad
H_1:\ x\mid\lambda\sim\mathcal N(\theta,\lambda),\quad\theta>0.
\end{equation}
Each test compares its statistic with a \emph{single global} threshold, set so that the false-alarm probability, averaged over $\lambda$, equals $\PF$.

For a fixed $\lambda$, every statistic that increases with $x$ thresholds $x$; the tests differ in how their thresholds change with $\lambda$. The Rao test, the most powerful (MP) test at $\theta$~\cite{king1987}, and the smoothed Rao test, whose statistic is the amplitude score of $\mathcal N(0,\lambda+\sigma^2)$, decide $H_1$ when
\begin{equation}\label{eq:rao-vs-lrt}
\begin{aligned}
 &\text{Rao:}&\frac{x}{\lambda}&>\kappa_0 &&\iff x>\kappa_0\lambda,\\
 &\text{MP at }\theta:&\frac{x-\theta/2}{\lambda}&>\kappa^\ast &&\iff x>\kappa^\ast\lambda+\frac\theta2,\\
 &\text{Smoothed:}&\frac{x}{\lambda+\sigma^2}&>\kappa_\sigma &&\iff x>\kappa_\sigma\lambda+\kappa_\sigma\sigma^2.
\end{aligned}
\end{equation}
Smoothing thus supplies the constant $\theta/2$ that the Rao test omits: the smoothed Rao test is most powerful for $\theta=2\kappa_\sigma\sigma^2$, whereas the Rao test, unless $\lambda$ is constant, is most powerful at no positive amplitude.

For a general background, the scalar mechanism holds up to two corrections. First, $U$ grows on average along $\E_0[\nabla U]=\bJ\bt$, which may differ from $\bt$; let $\bt_\parallel$ be the projection of $\bt$ on $\bJ\bt$ and $\omega=\|\bt_\parallel\|^2/\|\bt\|^2\le1$ the alignment factor. Near each observation, $U\approx\beta\,\bt_\parallel^\T\bx$ up to a constant, where the local slope $\beta>0$ plays the role of $1/\lambda$. Second, a remainder $D_\sigma$ collects what this picture omits: the component of $\bt$ orthogonal to $\bJ\bt$ and the nonlinearity of $U$. With the offset $\delta_\sigma=\kappa_\sigma\sigma^2$ that smoothing supplies and the offset $\delta_\theta=\tfrac12\omega\theta\|\bt\|^2$ that the amplitude requires, the smoothed Rao test, which thresholds $U_\sigma=-\bt^\T\bs_\sigma$ at $\kappa_\sigma$, decides $H_1$ exactly when $\ell(\theta;\bx)/\theta$, the statistic of the most powerful test, exceeds
\begin{equation}\label{eq:general-threshold}
 \tilde\kappa_\sigma=\kappa_\sigma+\beta\,(\delta_\sigma-\delta_\theta)+D_\sigma .
\end{equation}
In the scalar model, $\beta=1/\lambda$, $\delta_\theta=\theta/2$ and $D_\sigma=0$, so \eqref{eq:general-threshold} is the smoothed line of \eqref{eq:rao-vs-lrt}, written as a threshold on $(x-\theta/2)/\lambda$.

Setting $\PF$ absorbs any constant shift of $\tilde\kappa_\sigma$, so only its variation costs power: the \emph{regret}, the loss in detection probability relative to the most powerful test, is approximately proportional to $\Var_b[\tilde\kappa_\sigma]$, the variance under $H_0$ on the decision boundary of that test. If $D_\sigma$ is uncorrelated with $\beta$ there,
\begin{equation}\label{eq:leading}
 \Var_b[\tilde\kappa_\sigma]=\Var_b[\beta]\,(\delta_\sigma-\delta_\theta)^2+\Var_b[D_\sigma] .
\end{equation}
The first term is the scalar mechanism, weighted by how much the local scale varies; the second is the error outside the scalar model. The first vanishes at the \emph{matched} level $\bar\sigma_\theta$, at which $\delta_\sigma=\delta_\theta$:
\begin{equation}\label{eq:sigma-amplitude}
 \bar\sigma_\theta^2=\frac{\omega\theta\|\bt\|^2}{2\kappa_{\bar\sigma_\theta}} .
\end{equation}

\begin{lemma}[Amplitude tuning]\label{lem:amplitude}
Assume that
\begin{enumerate}
\item[(i)] on the boundary, $0<\Var_b[\beta]<\infty$, $\Var_b[D_\sigma]<\infty$, and $\beta$ is uncorrelated with $D_\sigma$;
\item[(ii)] $\delta_\sigma$ increases strictly with $\sigma$;
\item[(iii)] $c_\theta(\sigma)=\Var_b[D_\sigma]/\Var_b[\beta]$ is differentiable and nondecreasing in $\sigma$, at a rate nonincreasing in $\theta$;
\item[(iv)] $\Var_b[\tilde\kappa_\sigma]$ has a minimizer over $\sigma\ge0$.
\end{enumerate}
Let $\sigma^\ast_\theta$ be any such minimizer. Then:
\begin{enumerate}
\item[(a)] $\sigma^\ast_\theta>0$ for all sufficiently large $\theta$;
\item[(b)] $\sigma^\ast_\theta\le\bar\sigma_\theta$;
\item[(c)] $\sigma^\ast_\theta\le\sigma^\ast_{\theta'}$ whenever $\theta<\theta'$.
\end{enumerate}
\end{lemma}

Hence, the level that minimizes $\Var_b[\tilde\kappa_\sigma]$ is positive for strong targets and grows with the amplitude, bounded by the matched level. If the background is Gaussian given the neighboring spectra, as in compound-Gaussian clutter with texture known from the neighbors~\cite{conte1995}, and $\bt$ is an eigenvector of each conditional covariance matrix, the scalar picture is exact: $D_\sigma=0$, and the test at $\bar\sigma_\theta$ is most powerful (Corollary~1 in the supplementary material). Since the amplitude is unknown in practice, Section~\ref{sec:sigma} estimates it from the unlabeled scene.

\section{Spatially Adapted Detection (DARTS)}\label{sec:spatial}

DARTS extends the score-based detectors of Section \ref{sec:dart}
by conditioning the background model on spatial context. It combines the advantages of global and local background
modeling. Global models, such as Gaussian mixtures, learn
spectral populations from the entire scene, including pixels
of the same material that may be spatially distant. Local
detectors, such as the AMF, instead adapt to the background
near each pixel using its neighbors. DARTS combines these
approaches by learning a single spatial--spectral background
model from the entire scene, while conditioning the score
at each pixel on its local neighborhood.

Beyond exploiting spatial information, conditioning can
also simplify the background distribution. Pooling different
materials and illumination conditions may produce a
multimodal or heavy-tailed distribution, even when each
local population is approximately Gaussian. Neighboring
pixels help identify the relevant population, potentially
yielding a simpler, more nearly Gaussian conditional
distribution. This is particularly useful for Rao detection:
the score of a multimodal or heavy-tailed distribution
may decrease as the target amplitude increases, whereas
conditioning can mitigate this effect (as demonstrated in the upcoming numerical experiments).

\subsection{Conditional Score Detection}\label{sec:conditioning}
Let $\bx$ be the spectrum of a pixel and $\br$ collect its neighboring
spectra, excluding the center pixel. We assume that an additive target affects
only $\bx$, not $\br$. The joint density is then
\begin{equation}\label{eq:joint}
  p_\theta(\bx,\br)
  =p_0(\bx-\theta\bt\mid\br)\,p(\br).
\end{equation}
Differentiating at $\theta=0$ gives the conditional amplitude score
\begin{equation}\label{eq:U-cond}
  U(\bx\mid\br)=-\bt^\T\bs(\bx\mid\br),\qquad
  \bs(\bx\mid\br)=\nabla_{\bx}\log p_0(\bx\mid\br).
\end{equation}
Thresholding $U(\bx\mid\br)$ with a \emph{single global threshold}
therefore gives the locally most powerful test based on $(\bx,\br)$.
This provides a flexible analogue of local background modeling in
neighborhood-based variants of the AMF, without restricting the conditional
background to be Gaussian.

To learn the conditional score with DSM, we perturb only the center spectrum:
$\by=\bx+\sigma\beps$, where $\beps\sim\Normal(\mathbf0,\bI)$ is
independent of $(\bx,\br)$, while the neighboring spectra remain unchanged.
Consequently,
\begin{align}
  p_\sigma(\cdot\mid\br)
  &=p_0(\cdot\mid\br)*\Normal(\mathbf0,\sigma^2\bI),
    \label{eq:psigma-cond}\\
  U_\sigma(\bx\mid\br)
  &=-\bt^\T\nabla_{\bx}\log p_\sigma(\bx\mid\br).
    \label{eq:U-sigma-cond}
\end{align}
As in Section~\ref{sec:score-fit}, smoothing changes the score used by the
detector, not the observation evaluated at test time. Section~\ref{sec:finite-amplitude}
holds conditionally on $\br$, with $\bJ=\E[\bs(\bx\mid\br)\bs(\bx\mid\br)^\T]$.

\subsection{Spatial--Spectral Score Network}
\label{sec:cdsm}\label{sec:conv}

DARTS represents the neighborhood by a learned context
$\bc=h(\br)$ and estimates the conditional score using a
blind-spot convolutional network. The encoder first extracts
spectral features using a pointwise network, followed by
residual half-plane $2\times3$ convolutions applied in four
rotations. Their outputs are combined by a pointwise network
to produce $\bc$. The resulting receptive field covers a
$25\times25$ neighborhood, excluding the center pixel and
four corner pixels. Pixels excluded by the screening procedure
of Section~\ref{sec:screening} are masked in the context input.

A score head combines the noisy center spectrum $\by$,
the context $\bc$, and the noise level $\sigma$ to predict
the injected noise $\beps$. Through DSM, this yields an
estimate of the score of
$p_\sigma(\cdot\mid\bc)$, where conditioning on the learned
representation $\bc$ replaces conditioning on the full
neighborhood $\br$. The architecture and loss are shared
across the scene and across noise levels.

\subsection{Whitening and Residual Score Learning}

Hyperspectral spectra are typically highly correlated and
poorly conditioned, making direct score estimation challenging.
We therefore center and whiten the spectra using a
Ledoit--Wolf covariance estimate~\cite{ledoit2004},
applying the same linear transformation to the target
signature.

In the whitened coordinates, we model the noise predictor
as the sum of a Gaussian baseline and a learned residual:
\begin{equation}\label{eq:cond-eps}
  \hat\beps(\by,\bc,\sigma)
  =\sigma a_\sigma^2\by+
  \nabla_{\by}\psi(\by,\bc,\sigma),
  \qquad a_\sigma^2=\frac{1}{1+\sigma^2},
\end{equation}
where $\psi$ is a neural network with a scalar output.
The resulting score estimate is
$\shat_\sigma=-\hat\beps/\sigma$. The linear term is the exact noise predictor for a standard
Gaussian background and yields the globally whitened AMF
when $\psi=0$. The second term captures departures
from this baseline, including context-dependent and
non-Gaussian structure. It operates through learned latent
features while producing a score in the original spectral
dimension. Expressing the residual as a gradient of a learned potential $\psi(\cdot)$
ensures that the estimated score is a conservative vector
field, consistent with the gradient of a log-density.

\subsection{Screening}\label{sec:screening}

DSM learns the distribution of its training samples, whereas target detection requires the score of the target-free background. When training directly on a scene that may contain targets, target contamination can bias the learned score and degrade detection performance. Following the use of coarse detection for background sample selection in hyperspectral imaging~\cite{osvae}, we adopt a simple screening procedure. We compute the one-sided AMF statistic and exclude the $10\%$ of pixels with the highest scores from the training loss and from the spatial context inputs. These pixels remain eligible for detection. Screening reduces target contamination but does not guarantee a target-free training set.

Since AMF relies on the target signature, screening makes the background training specific to that signature. This limitation can be avoided when target-free data from the same background distribution are available, for example from an earlier acquisition. In this case, the model can be trained without screening and reused for arbitrary target signatures. In either setting, screening the evaluated scene also provides candidate target pixels for the noise-level selection procedure of Section~\ref{sec:sigma}, without requiring target labels.

\subsection{Training}\label{sec:training}
Each training crop is randomly rotated or reflected, and its center spectra are perturbed at a sampled noise level. A fifth of the unscreened pixels are held out from the training loss and reserved for choosing the noise level. Held-out pixels remain available as context inputs but are never used as training centers.

\subsection{Choosing the Noise Level}\label{sec:sigma}

A key challenge in DSM is choosing the right noise level. We already addressed some of the considerations but have no provable recipe for an optimal choice that works well on arbitrary targets and backgrounds.
We therefore select the level empirically, without target labels, in two stages. First, we estimate a representative target amplitude by matching the response of screened scene pixels $\mathcal S$ across noise levels to the response of held-out pixels $\mathcal H$ with synthetic targets added. Second, we choose the level giving the highest held-out detection probability at amplitudes near this estimate.

The first stage counts, at each noise level, the pixels that signal a target. With $\hat\ell_\sigma$ the learned log-likelihood ratio \eqref{eq:llr}, a pixel $\bx$ is \emph{loud} at level $\sigma$ if
\begin{equation}\label{eq:loud}
  \frac{1}{|A|}\sum_{a\in A}\exp\hat\ell_\sigma(a;\bx+\sigma\beps)\ \ge\ \frac1\alpha ,
\end{equation}
where $A$ is a finite set of candidate amplitudes, $\beps$ is independent standard Gaussian noise, and $\alpha=10^{-2}$. This threshold is motivated by background pixels before screening, for which the identity $\E_{\by\sim p_\sigma}[p_\sigma(\by-a\bt)/p_\sigma(\by)]=1$ and Markov's inequality bound the probability of the event by $\alpha$ under the exact model. The response of $\mathcal S$ is its loud fraction $r(\sigma)$. A stronger target stays loud up to a larger noise level, so the level at which $r(\sigma)$ falls indicates the amplitude. The reference response $r_{\theta,\rho}(\sigma)$ is that of the pixels that the screen selects from $\mathcal H$ after $\theta\bt$ is added to a fraction $\rho$ of them. With each response normalized by its maximum over the noise-level grid, $\bar r=r/\max_\sigma r$,
\begin{equation}\label{eq:theta-hat}
  (\hat\theta,\hat\rho)=\arg\min_{\theta,\rho}\ \sum_{\sigma}\bigl(\bar r(\sigma)-\bar r_{\theta,\rho}(\sigma)\bigr)^2,
\end{equation}
where $\theta$, $\rho$, and $\sigma$ range over grids and the target fraction $\rho$ is a nuisance parameter.

Noise-level selection:
Let $\hat P_{\mathrm D}(\sigma;\theta)$ be the fraction of pixels of $\mathcal H$ with $\theta\bt$ added whose Rao statistic at level $\sigma$ exceeds its threshold $\kappa_\sigma$, estimated as the $(1-\PF)$ quantile of the statistic over $\mathcal H$. This threshold sets a surrogate operating point for noise-level selection: because $\mathcal H$ is drawn after signature-dependent screening, it is not in general a calibrated global false-alarm threshold. The rule selects
\begin{equation}\label{eq:sigma-hat}
  \hat\sigma=\arg\max_{\sigma}\ \sum_{\hat\theta/2\le\theta\le\hat\theta}\hat P_{\mathrm D}(\sigma;\theta);
\end{equation}
averaging over amplitudes between $\hat\theta/2$ and $\hat\theta$ reduces sensitivity to amplitude-estimation error. Unless stated otherwise, the plug-in GLRT is evaluated at the same level $\hat\sigma$. Algorithm~\ref{alg:darts} summarizes the procedure.

\makeatletter\@ifundefined{c@dartsalg}{\newcounter{dartsalg}}{}\makeatother
\begin{figure}[!t]
\renewcommand{\algorithmicrequire}{\textbf{Input:}}%
\renewcommand{\algorithmicensure}{\textbf{Output:}}%
\refstepcounter{dartsalg}\label{alg:darts}%
\hrule height 0.8pt\vspace{3pt}
\noindent\textbf{Algorithm~\thedartsalg:} DARTS\par
\vspace{3pt}\hrule\vspace{4pt}
\footnotesize
\begin{algorithmic}[1]\setlength{\itemsep}{2.5pt}
\REQUIRE scene $\{\bx_i\}$, signature $\bt$, false-alarm probability $\PF$, grid of noise levels
\ENSURE detection statistic for every pixel
\STATE Whiten the spectra. Screen the $10\%$ of pixels with the largest one-sided AMF statistics ($\mathcal S$); hold out a fifth of the rest ($\mathcal H$).
\FOR{each training step}\setlength{\itemsep}{2.5pt}
  \STATE Draw a crop, $\sigma$, and $\beps\sim\Normal(\mathbf 0,\bI)$; set $\by=\bx+\sigma\beps$ at each center.
  \STATE Encode the unscreened clean neighbors into $\bc$.
  \STATE $\hat\beps=\nabla_{\by}\psi(\by,\bc,\sigma)+\sigma a_\sigma^2\by$ \eqref{eq:cond-eps}.
  \STATE Minimize $w(\sigma)\|\hat\beps-\beps\|^2$ over centers outside $\mathcal S\cup\mathcal H$.
\ENDFOR
\STATE $r(\sigma)\leftarrow$ fraction of $\mathcal S$ that is loud \eqref{eq:loud}.
\STATE Add $\theta\bt$ to a fraction $\rho$ of $\mathcal H$; screen and compute $r_{\theta,\rho}(\sigma)$. Normalize each response by its maximum.
\STATE $(\hat\theta,\hat\rho)=\arg\min_{\theta,\rho}\sum_\sigma(\bar r-\bar r_{\theta,\rho})^2$.
\STATE $\kappa_\sigma\leftarrow$ the $(1-\PF)$ quantile of the Rao statistic at level $\sigma$ over $\mathcal H$, the surrogate operating point used for selection.
\STATE $\hat\sigma=\arg\max_\sigma\sum_{\hat\theta/2\le\theta\le\hat\theta}\hat P_{\mathrm D}(\sigma;\theta)$ on $\mathcal H$, with threshold $\kappa_\sigma$.
\STATE Return $\hat U(\bx\mid\br)=-\bt^\T\shat_{\hat\sigma}(\bx\mid\bc)$ for every pixel.
\end{algorithmic}
\vspace{3pt}\hrule height 0.8pt
\end{figure}

\section{Experiments}\label{sec:experiments}
Four experiments evaluate DARTS and test the analysis. Experiment~1 compares DARTS with model-based and learned detectors, and with its plug-in GLRT, on scenes with real targets or weak implants. Experiment~2 uses a synthetic scene with known densities to study spatial conditioning. Experiment~3 examines how the noise level changes the Rao test at nonzero amplitudes, and Experiment~4 assesses the noise-level rule against the best level and simpler choices.

\subsection{Common Setup}
All detectors receive the target signature; its amplitude is unknown. San Diego~\cite{htdmamba} and ABU-beach-4~\cite{kang2017} contain real targets, whose signature is the mean of the labeled target pixels minus the scene mean. Pavia University~\cite{paviau} and MUUFL campus~1~\cite{muufldata} receive additive implants in one of every $100$ background pixels, along class-mean spectra and laboratory cloth signatures, respectively. Real instances of the implanted material, which on MUUFL comprise every labeled cloth panel and its border~\cite{bullwinkle}, are excluded from scoring. We report the area under the ROC curve (AUC); $\PD@10^{-3}$ (below, $\PD$), the largest detection probability at a false-alarm rate of at most $10^{-3}$; and the partial AUC up to that rate (pAUC), standardized so that $0.5$ corresponds to chance. Table~\ref{tab:detectors} lists the detectors.

\begin{table}[t]
\centering
\caption{Detectors and their acronyms.}
\label{tab:detectors}
\footnotesize
\begin{tabular}{@{}lp{0.56\columnwidth}@{}}
\toprule
Acronym & Detector \\
\midrule
AMF & Adaptive matched filter~\cite{robey1992} \\
ACE & Adaptive coherence estimator~\cite{kraut1999} \\
CEM & Constrained energy minimization~\cite{farrand1997} \\
Local AMF, ACE & AMF and ACE with the mean and covariance of a window around the pixel \\
GMM-Rao, GMM-GLRT & Rao test and GLRT under a Gaussian mixture model (GMM)~\cite{stein2002,gmmlevin}; \emph{window}: mixture weights from a window around the pixel \\
E-CEM & Ensemble-based cascaded CEM~\cite{ecem} \\
hCEM & Hierarchical suppression CEM~\cite{hcem} \\
LRao & Rao detector with a nonlinearity learned from background data~\cite{lrao} \\
OS-VAE & Background representation by a subspace-guided variational autoencoder~\cite{osvae} \\
TSTTD & Triplet spectral-wise transformer~\cite{tsttd} \\
CS-TTD & Triplet transformer for compressive detection~\cite{csttd} \\
HTD-Mamba & Pyramid state-space model~\cite{htdmamba} \\
DART & DSM background score without spatial context~\cite{mlsp2026}, used in the Rao test unless stated otherwise \\
DARTS & Neighbor-conditioned DSM background score (Section~\ref{sec:spatial}), used in the Rao test at $\hat\sigma$ unless stated otherwise \\
\bottomrule
\end{tabular}
\end{table}

\subsection{Implementation}\label{sec:implementation}
\paragraph{DARTS}
DARTS whitens the spectra with a Ledoit--Wolf covariance estimate $\hat\bC_{\mathrm{LW}}$~\cite{ledoit2004}, so that, in the Gaussian case of Section~\ref{sec:loading}, noise at level $\sigma$ corresponds to loading by $\sigma^2\hat\bC_{\mathrm{LW}}$ rather than $\sigma^2\bI$. The network receives the variance-preserving input $a_\sigma\by$, with loss weight $w(\sigma)=a_\sigma^{-2}$, and has $3.4\times10^4$ to $4.0\times10^4$ parameters, depending on the number of spectral bands. It is trained with noise levels drawn log-uniformly between $0.005$ and $4$, using AdamW for at most $20{,}000$ steps; in Experiment~1, and on MUUFL in Experiments~3 and~4, training is stopped early on the held-out loss. The noise-level rule uses $16$ levels between $0.005$ and $3.76$, and the plug-in GLRT maximizes \eqref{eq:llr}, which for DARTS is a difference of potentials, over a grid of amplitudes.

\paragraph{Other detectors}
The GMMs, fitted to the same training pixels, have full covariance matrices and $2$ to $16$ components, so that their parameter counts are comparable to that of DARTS. E-CEM and hCEM use their authors' settings. The learned detectors use the authors' code and, when available, their checkpoint for the scene; otherwise, we report the saved checkpoint with the highest AUC on the scene, following the released implementations of TSTTD and HTD-Mamba.

\begin{table*}[t]
\centering
\caption{Experiment~1: AUC, $\PD@10^{-3}$, and pAUC on two scenes with real targets and two with weak implanted targets. Time: seconds to compute the detection map from the fitted or trained model, mean over the scenes, on an Apple M4 Pro (GPU for DARTS, TSTTD, CS-TTD, and HTD-Mamba; CPU otherwise). \textsuperscript{\dag}Reference: the plug-in GLRT of DARTS at the level the rule selects for it. Bold and underlined: best and second-best $\PD$ on each scene among the rows without a dagger.}
\label{tab:exp1}
\footnotesize
\setlength{\tabcolsep}{2.6pt}
\begin{tabular*}{\textwidth}{@{\extracolsep{\fill}}lccccccccccccc@{}}
\toprule
 & \multicolumn{3}{c}{San Diego} & \multicolumn{3}{c}{ABU-beach-4} & \multicolumn{3}{c}{Pavia University} & \multicolumn{3}{c}{MUUFL} & \\
\cmidrule(lr){2-4}\cmidrule(lr){5-7}\cmidrule(lr){8-10}\cmidrule(lr){11-13}
Detector & AUC & $\PD$ & pAUC & AUC & $\PD$ & pAUC & AUC & $\PD$ & pAUC & AUC & $\PD$ & pAUC & Time (s) \\
\midrule
AMF & 0.9996 & 0.828 & 0.871 & 0.9418 & 0.471 & 0.699 & 0.9879 & 0.292 & 0.564 & 0.9936 & 0.479 & 0.627 & 0.01 \\
ACE & 0.9997 & 0.879 & 0.882 & 0.9370 & 0.353 & 0.647 & 0.9888 & 0.495 & 0.673 & 0.9944 & 0.774 & 0.811 & 0.04 \\
CEM & 0.9997 & 0.862 & 0.889 & 0.9419 & 0.574 & 0.708 & 0.8994 & 0.065 & 0.521 & 0.9937 & 0.435 & 0.615 & 0.009 \\
Local AMF & 0.9994 & 0.810 & 0.867 & 0.9224 & 0.500 & 0.718 & 0.9927 & 0.396 & 0.594 & 0.9981 & 0.590 & 0.635 & 15 \\
Local ACE & 0.9996 & \underline{0.897} & 0.876 & 0.9140 & 0.338 & 0.611 & 0.9931 & 0.588 & 0.712 & 0.9984 & 0.850 & 0.836 & 15 \\
GMM-Rao & 0.9994 & 0.793 & 0.851 & 0.7772 & 0.000 & 0.500 & 0.9931 & 0.596 & 0.735 & 0.9850 & 0.071 & 0.514 & 0.08 \\
GMM-GLRT & 0.9994 & 0.793 & 0.850 & 0.9551 & 0.515 & 0.702 & 0.9949 & 0.619 & 0.724 & 0.9989 & 0.956 & 0.938 & 2.1 \\
GMM-Rao, window & 0.9994 & 0.793 & 0.851 & 0.7804 & 0.000 & 0.500 & 0.9933 & 0.616 & 0.746 & 0.9848 & 0.070 & 0.516 & 0.29 \\
GMM-GLRT, window & 0.9994 & 0.793 & 0.850 & 0.9486 & 0.529 & 0.708 & 0.9950 & \underline{0.620} & 0.729 & 0.9989 & \underline{0.957} & 0.943 & 2.4 \\
E-CEM & 1.0000 & \textbf{1.000} & 1.000 & 0.9662 & \underline{0.618} & 0.768 & 0.6763 & 0.012 & 0.504 & 0.7797 & 0.004 & 0.502 & 1.3 \\
hCEM & 0.9905 & 0.862 & 0.897 & 0.8771 & 0.485 & 0.721 & 0.5289 & 0.010 & 0.502 & 0.8544 & 0.061 & 0.514 & 0.06 \\
\midrule[\heavyrulewidth]
LRao & 0.9996 & 0.862 & 0.888 & 0.9238 & 0.426 & 0.654 & 0.9743 & 0.125 & 0.523 & 0.9940 & 0.383 & 0.570 & 4.8 \\
OS-VAE & 0.8997 & 0.466 & 0.710 & 0.8314 & 0.176 & 0.574 & 0.7767 & 0.013 & 0.503 & 0.8506 & 0.306 & 0.590 & 0.25 \\
TSTTD & 0.9966 & 0.793 & 0.870 & 0.9453 & 0.103 & 0.541 & 0.7773 & 0.000 & 0.500 & 0.6328 & 0.009 & 0.503 & 9.8 \\
CS-TTD & 1.0000 & \textbf{1.000} & 0.992 & 0.9712 & 0.588 & 0.745 & 0.9540 & 0.138 & 0.537 & 0.7828 & 0.003 & 0.501 & 0.43 \\
HTD-Mamba & 0.9998 & \textbf{1.000} & 0.888 & 0.9923 & 0.397 & 0.638 & 0.6463 & 0.000 & 0.500 & 0.9544 & 0.245 & 0.565 & 8.8 \\
\midrule[\heavyrulewidth]
DARTS & 0.9987 & \underline{0.897} & 0.843 & 0.9332 & \textbf{0.647} & 0.778 & 0.9978 & \textbf{0.904} & 0.906 & 0.9996 & \textbf{0.972} & 0.963 & 0.04 \\
DARTS, GLRT at $\hat\sigma_{\mathrm G}$\textsuperscript{\dag} & 0.9977 & 0.879 & 0.837 & 0.9558 & 0.603 & 0.765 & 0.9983 & 0.909 & 0.871 & 0.9998 & 0.975 & 0.928 & 0.76 \\
\bottomrule
\end{tabular*}
\end{table*}

\begin{figure*}[t]
\centering
\includegraphics[width=0.64\textwidth]{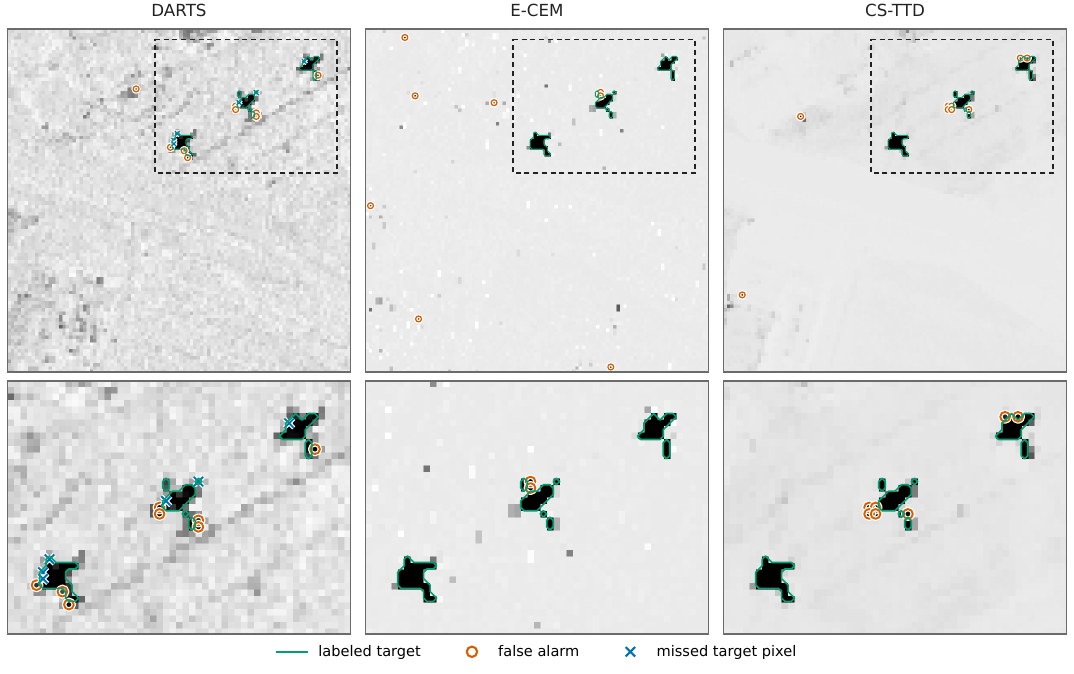}
\caption{Experiment~1: detection maps on San Diego at $\PF=10^{-3}$ for DARTS, E-CEM, and CS-TTD. Top: the scene; bottom: the region of the three aircraft (dashed box). Each statistic is standardized by its background mean and standard deviation and shown on a gray scale that saturates at $1.5$ times its threshold (darker is larger). Green outlines: labeled targets; orange circles: false alarms; blue crosses: missed target pixels.}
\label{fig:sandiego}
\end{figure*}

\subsection{Experiment 1: Comparison on Hyperspectral Scenes}\label{sec:exp-hsi}

Our main experiments evaluate the detection performance of DARTS and competing algorithms on real hyperspectral scenes. We compare to both classical model-based baselines and modern detectors based on deep learning. The bottom line is that DARTS achieves the highest $\PD$ on three of four scenes. In the San Diego scene, DARTS loses to E-CEM, CS-TTD and HTD-Mamba. But a careful zoom in on the detection maps (Fig.~\ref{fig:sandiego}) reveals that nearly all DARTS false alarms lie immediately outside their masks whereas, for example, E-CEM has many far away false alarms which are clear negatives. Overall, we believe these experiments clearly demonstrate DARTS' strong detection performance.

To gain more intuition on DARTS performance we also report a variant of DARTS in the bottom of Table~\ref{tab:exp1}. It uses the DARTS score but replaces Rao with GLRT, at the noise level that our rule selects for the GLRT. Rao outperforms this GLRT on the two scenes with real targets and is within $0.005$ in $\PD$ on the implanted ones, while the GLRT has a high increase in computational complexity. This demonstrates again the advantages of our Rao based DARTS.

{\rm{Details: }} Pavia University receives class~9 at amplitude $0.75$, the smallest tested amplitude at which the AMF detects at least $10\%$ of the implants at $\PF=10^{-3}$, and MUUFL receives signature~0 at amplitude $0.1$. The final row of Table~\ref{tab:exp1}, marked with a dagger, is the plug-in GLRT of the same DARTS model at the level $\hat\sigma_{\mathrm G}$ that the rule selects when its second stage maximizes the held-out detection probability of the GLRT instead of the Rao test.

\subsection{Experiment 2: Spatial Conditioning on a Synthetic Scene}\label{sec:exp1}

\begin{figure*}[t]
\centering
\includegraphics[width=0.75\textwidth]{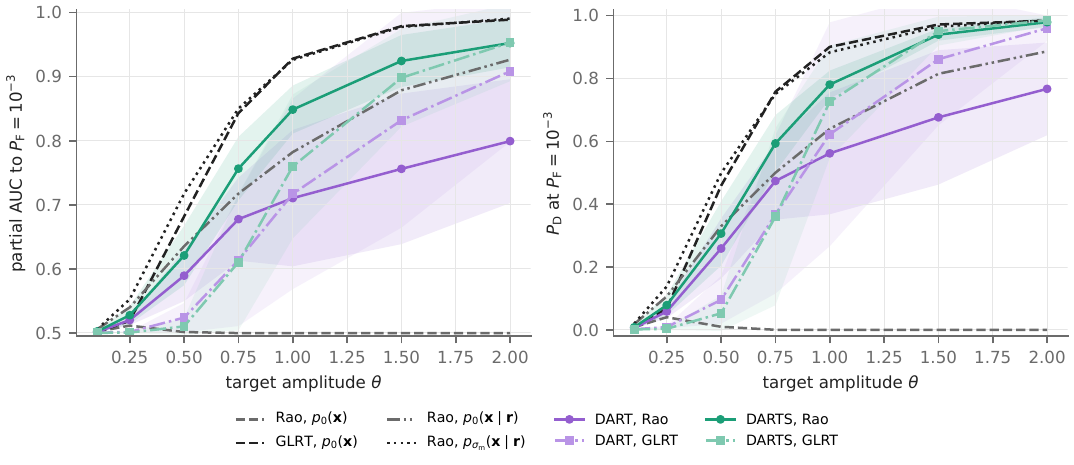}
\caption{Experiment~2: pAUC (left) and $\PD@10^{-3}$ (right) versus the
target amplitude $\theta$ on the synthetic scene; mean over five seeds, with bands indicating one standard deviation of the learned detectors.
Dashed: Rao test (gray) and GLRT (black) of the exact scene density $p_0(\bx)$. Dash-dot-dotted gray: Rao test of the exact density $p_0(\bx\mid\br)$ given the true region $\br$ of the pixel; dotted black: the same, smoothed at the matched level $\sigma_{\mathrm m}=\bar\sigma_\theta$ \eqref{eq:sigma-amplitude}. Solid and dash-dotted with markers: Rao test and plug-in GLRT of DART (purple) and DARTS (green), each at its own $\hat\sigma$, with the GLRT in a lighter tint.}
\label{fig:spatial}
\end{figure*}

Our second experiment considers the differences between Rao and GLRT detection and the benefits of spatial conditioning in a synthetic and controlled experiment.
 We begin with the context-free DART detectors in the purple curves in Figure~\ref{fig:spatial}. As expected, Rao performs better for weak targets, whereas GLRT gains an advantage at larger amplitudes. Next, incorporating spatial context through the green DARTS curves substantially improves both detectors. Moreover, Rao retains its advantage over GLRT across a much wider range of amplitudes.

Since this is a controlled synthetic experiment, we can also compute the exact Rao and GLRT statistics from the known background density, eliminating score-estimation errors. Here, the difference is even more striking: the exact unconditional Rao test has almost no detection power over the tested amplitudes, whereas the GLRT improves rapidly as the targets become stronger. This illustrates how the local optimality of Rao can fail at finite amplitudes when different background populations are pooled into a single distribution. Conditioning on the true region, $p_0(\bx\mid\br)$, removes this collapse, although the conditional Rao test still trails the exact GLRT beyond the weakest targets. Remarkably, smoothing the conditional density at the matched level \eqref{eq:sigma-amplitude} closes this gap, since it supplies the amplitude-dependent offset that the Rao test omits (Section~\ref{sec:finite-amplitude}). Overall, these results demonstrate that spatial conditioning can substantially extend the useful operating range of Rao detection.

{\em{Details: }}
The synthetic scene has $256\times256$ pixels, ten spectral bands, and $80$ regions, each generated from one of eight Gaussian components with a randomly scaled covariance. Marginalizing the scale yields the exact scene density $p_0(\bx)$, a Student-$t$ mixture with four degrees of freedom, whereas the density $p_0(\bx\mid\br)$ given the true region $\br$ is Gaussian. Targets along a signature of norm three are implanted at amplitudes from $0.1$ to $2$. The smoothed oracle uses the matched level $\sigma_{\mathrm m}=\bar\sigma_\theta$ of \eqref{eq:sigma-amplitude} at the true amplitude. DART and DARTS are fitted on the implant-free scene with five seeds.

\subsection{Experiment 3: Noise Level at Nonzero Amplitudes}\label{sec:exp-raoglrt}

\begin{figure*}[t]
\centering
\includegraphics[width=0.80\textwidth]{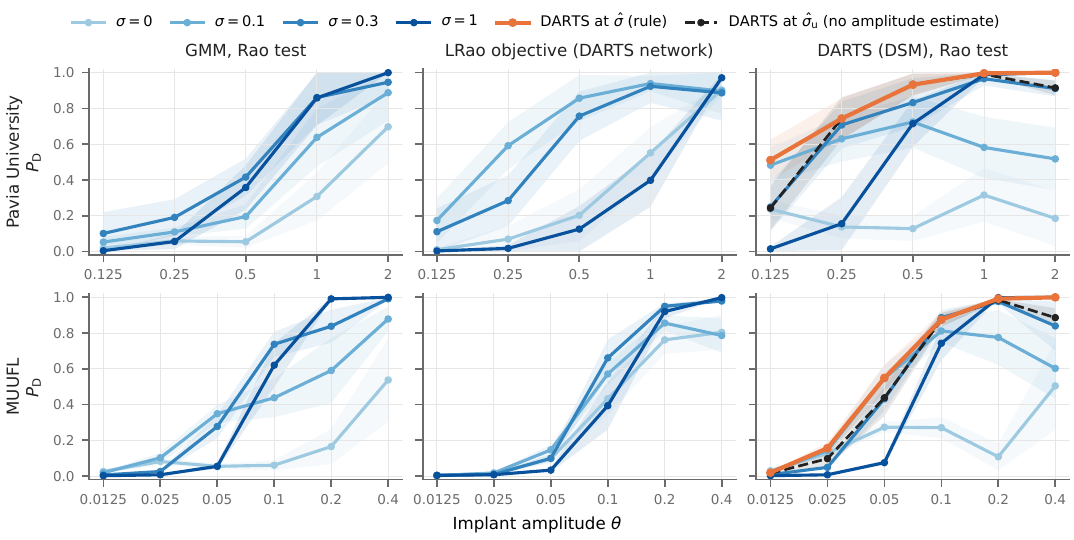}
\caption{Experiment~3: $\PD@10^{-3}$ versus the implant amplitude on Pavia University (top, nine class means) and MUUFL (bottom, four cloth signatures), mean over signatures. Left: the Rao test of the GMM, smoothed exactly at level $\sigma$. Middle: the DARTS network trained with the LRao objective and input noise of level $\sigma$. Right: DARTS at the grid levels nearest to each $\sigma$ ($0.005$, $0.11$, $0.27$, and $1$), at the level $\hat\sigma$ of the rule (orange), and at the level $\hat\sigma_{\mathrm u}$ selected without the amplitude estimate (dashed). Shaded: $\pm$ half a standard deviation over signatures.}
\label{fig:exp3}
\end{figure*}

Our third experiment in
Figure~\ref{fig:exp3} demonstrates that smoothing tunes the Rao test to the target amplitude. The use of additive noise in DSM improves Rao rather than merely regularizing score estimation. The best noise level depends strongly on target strength: smaller levels generally favor weaker targets, whereas larger levels can substantially improve detection of stronger targets. Remarkably, at a fixed noise level, detection probability can even decrease as the target amplitude increases. This behavior appears across different background models and training objectives, and motivates adapting the smoothing level to the target amplitude.

To support these claims, we first examine a simple GMM model (left column), where smoothing is performed analytically on a fixed fitted density. Increasing the noise level shifts the range of amplitudes over which the Rao test performs well toward stronger targets, consistent with \eqref{eq:sigma-amplitude}. On MUUFL, for example, $\sigma=1$ performs best for the two strongest implants but worst for the weakest. Thus, amplitude-dependent smoothing is not specific to neural score estimation or DSM.
Next, the same qualitative behavior appears when the DARTS network is trained with the LRao objective instead of DSM (middle column). LRao can also benefit from adding properly tuned artificial noise.  This shows that amplitude tuning is not specific to the training objective.

{\em{Details: }}
Targets are implanted in Pavia University along each of its nine class means, at amplitudes from $0.125$ to $2$, and in MUUFL along each of its four cloth signatures, at amplitudes from $0.0125$ to $0.4$. Three score models are evaluated across noise levels. The first is the GMM, smoothed exactly by adding $\sigma^2\bI$ to the covariance matrix of each component in the whitened coordinates. The second is the DARTS network trained for $6000$ steps with the signature-free LRao objective~\cite{lrao} and Gaussian input noise of level $\sigma$, so that it differs from DARTS only in its training; we report the more favorable of its last and best held-out checkpoints, a choice that uses the labels. The third is DARTS, trained once per background on the implant-free scene and evaluated at fixed levels of its grid, at $\hat\sigma$, and at the level $\hat\sigma_{\mathrm u}$ that the rule selects without its amplitude estimate, by maximizing the sum in \eqref{eq:sigma-hat} over the entire amplitude grid.

\subsection{Experiment 4: Noise-Level Selection}
\label{sec:exp-sigma}
\begin{figure*}[t]
\centering
\includegraphics[width=0.76\textwidth]{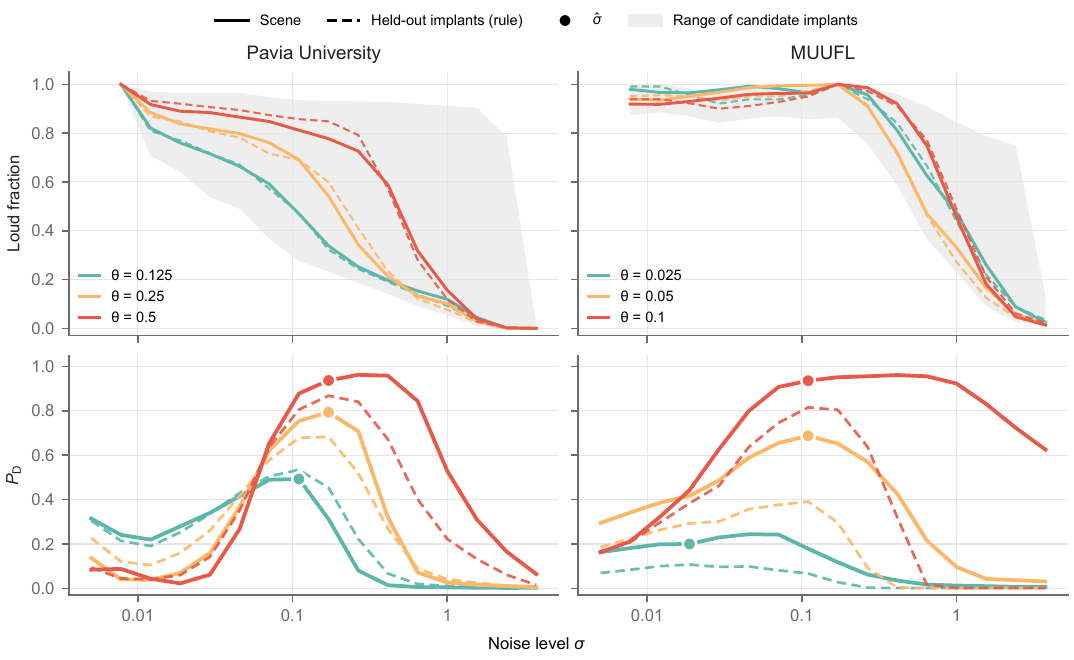}
\caption{Experiment~4: the noise-level rule on Pavia University (class~7, left) and MUUFL (signature~0, right), at three amplitudes each (teal, orange, red, from the weakest). Top: response of the screened pixels versus $\sigma$, normalized by its maximum, for the scene (solid) and the fitted reference response \eqref{eq:theta-hat} (dashed); gray: range over the candidate implants. Bottom: $\PD@10^{-3}$ versus $\sigma$ on the scene (solid) and on held-out pixels averaged from $\hat\theta/2$ to $\hat\theta$ (dashed); dots: $\hat\sigma$.}
\label{fig:sigma}
\end{figure*}

Next, we evaluate the proposed noise-level selection rule on the scenes of Experiments~1 and~3, comparing it with five alternatives (Table~\ref{tab:rules}). The smallest level provides a baseline with minimal smoothing, while the best level for each scene, selected using target labels, serves as an oracle reference. The \emph{one level per signature} baseline selects the level with the highest mean $\PD$ across amplitudes of the same signature, also using labels. The \emph{no amplitude estimate} variant omits the first stage of our rule and selects a level by maximizing \eqref{eq:sigma-hat} over the entire amplitude grid. Finally, the \emph{matched level} is obtained from \eqref{eq:sigma-amplitude} using the true target amplitude. Figure~\ref{fig:sigma} illustrates the selection procedure on representative signatures from both backgrounds.

\begin{table}[t]
\centering
\caption{Experiment~4: Mean $\PD@10^{-3}$ for different noise-level selection methods. Results are averaged over 45 Pavia University and 24 MUUFL implanted scenes from Experiment~3 and the four scenes of Experiment~1. $\dagger$: selected using target labels. $\ddagger$: uses the true amplitude; for San Diego and ABU-beach-4, the amplitude giving the highest $\PD$.}
\label{tab:rules}
\begin{tabular}{lccc}
\toprule
Noise level & Pavia U. & MUUFL & Exp.~1 \\
\midrule
Smallest level & 0.200 & 0.219 & 0.187 \\
One level per signature $\dagger$ & 0.767 & 0.551 & --- \\
No amplitude estimate & 0.765 & 0.549 & 0.841 \\
Matched level $\ddagger$ & 0.837 & 0.584 & 0.853 \\
\textbf{Proposed rule ($\hat\sigma$)} &
\textbf{0.837} & \textbf{0.598} & \textbf{0.855} \\
Best level per scene $\dagger$ & 0.844 & 0.610 & 0.855 \\
\bottomrule
\end{tabular}
\end{table}

The proposed rule nearly matches the best noise level selected with target labels, across a wide range of amplitudes and backgrounds (Table~\ref{tab:rules}). On the implanted Pavia University and MUUFL scenes, its mean $\PD$ is $0.837$ and $0.598$, respectively, compared with $0.844$ and $0.610$ for the best level selected separately for each scene. On all four scenes of Experiment~1, the rule also attains the highest $\PD$ among the tested levels. Thus, most of the benefit of amplitude-dependent smoothing can be recovered without knowing the target amplitudes or labels.

The right column of Fig.~\ref{fig:exp3} illustrates why amplitude-aware selection is important. Different fixed noise levels perform best at different amplitudes, and at some levels detection probability even decreases as targets become stronger. In contrast, our selection rule (orange) tracks the best fixed-level performance across amplitudes on both backgrounds. Without amplitude estimation (dashed), the rule performs similarly at intermediate amplitudes but loses detection power at both extremes. Indeed, this variant nearly matches the best single level per signature, even when that level is chosen using labels (Table~\ref{tab:rules}). The remaining gap arises because no single level performs best across all amplitudes. Estimating the amplitude allows the rule to adapt and recover most of the gain from scene-specific selection.

Figure~\ref{fig:sigma} illustrates how the rule achieves this adaptation. The top panels show that synthetic implants with amplitudes near the estimated $\hat\theta$ reproduce the response of the screened scene pixels across noise levels. The bottom panels show that their held-out detection probabilities peak near the levels that maximize detection on the scene. Thus, matching the screened-pixel response provides an estimate of the target amplitude that guides the selection of a favorable smoothing level.

The main limitation arises for the weakest targets, which have little effect on the screened-pixel response and are therefore difficult to estimate. All $15$ cases in which $\hat\theta$ exceeds the true amplitude by more than half an octave occur at the two weakest amplitudes tested on each background. Nevertheless, averaging held-out $\PD$ over amplitudes from $\hat\theta/2$ to $\hat\theta$ keeps the resulting loss relative to the best level below $0.04$.

Finally, the theoretical amplitude-matching criterion \eqref{eq:sigma-amplitude}, evaluated at the true amplitude, selects a level whose $\PD$ is within $0.02$ of the best on $57$ of the $69$ implanted scenes and all four scenes of Experiment~1, supporting its applicability beyond Corollary~1. Accounting for the alignment factor $\omega$ is important, as setting $\omega=1$ systematically selects excessively large noise levels and reduces detection performance.

{\em{Details: }}
The \emph{matched level} is the grid level closest to the solution of \eqref{eq:sigma-amplitude} with the true amplitude, where $\kappa$ is the threshold of the test on the scene and $\bJ\bt$ is estimated as the mean gradient $\E_0[\nabla U]$ of the learned amplitude score (Section~\ref{sec:finite-amplitude}) at the smallest level.

\section{Discussion and Future Work}\label{sec:discussion}
This work used a background score learned by DSM as the input to the Rao test. For weak targets, the test needs only the score along the signature, and the score error in that direction bounds its loss of local detection power. Beyond this local regime, two properties of the learned score proved important. Conditioning the score on neighboring observations counters the loss of power caused by pooling distinct background populations into a single distribution. Even with the exact density, the Rao test on the pooled distribution could be nearly powerless, whereas conditioning restored its power. Smoothing, which DSM introduces for estimation, also tunes the Rao test to a target amplitude, so that a single score evaluation per pixel remains effective for stronger targets. Choosing the noise level without labels retained most of this benefit. With both properties in place, the Rao test performed similarly to its plug-in GLRT, and better for weaker targets, at a fraction of the cost. Used with the learned background, this classical test attained the highest detection probability on most scenes, whereas detectors that learn the detection rule varied widely across scenes. Several questions remain open, from the choice of noise level to broader detection strategies; we discuss them below.

\paragraph{Optimal noise level}
Lemma~\ref{lem:amplitude} only bounds the level that minimizes $\Var_b[\tilde\kappa_\sigma]$ by the matched level, yet with the true amplitude the matched level attains nearly the detection probability of the best level on most of the evaluated scenes. A characterization of the level that maximizes the detection probability for general backgrounds would explain this agreement, and could replace the amplitude estimate of the rule by a design criterion stated as a prescribed detection probability, as in point-optimal testing~\cite{king1987}. The lemma assumes the exact smoothed score; relating the regret to the score error at level $\sigma$, which DSM measures under $p_\sigma$, would connect it to Lemma~\ref{lem:regret}.

\paragraph{Adaptive smoothing}
The method uses one noise level per scene and isotropic noise in the whitened coordinates, and both are compromises. When target amplitudes vary within a scene, no single level is matched to all of them, which motivates a level chosen per pixel from its context, or a statistic that combines evidence across levels. The signatures are also misaligned with $\bJ\bt$, with $\omega$ well below one; the analysis suggests that noise with covariance proportional to $\bJ^{-1}$, the inverse Fisher information matrix of the conditional model, would remove this misalignment for every signature. For these statistics, as for the present one, setting a label-free threshold at a prescribed false-alarm probability is the essential difficulty.

\paragraph{Background contamination}
A flexible score can absorb a recurring target as a mode of the background, and screening limits this contamination without excluding it. How much contamination a learned score tolerates before detection deteriorates, and how this depends on the strength, spatial extent, and fraction of the targets, remains open. The answer would establish when screening suffices, when a model trained on an earlier target-free acquisition is preferable, and when the training itself should be made robust.

\paragraph{Training objective}
Amplitude tuning is not specific to DSM: the same network trained with the LRao objective and input noise reproduces it. The two objectives are complementary. DSM fits the score in every direction and at every noise level in a single run, whereas the signature-free LRao objective maximizes local detection power but requires one run per level, and, in our experiments, trails DSM for weak targets. On noisy inputs, both are optimized by the smoothed score, so they can be combined in a single loss: subtracting from the DSM loss the linear Fisher information of the noise-conditioned network, averaged over the noise levels, would train one model at all levels while directing the fit toward local detection power. DSM would in turn fix the scale that the LRao objective leaves free and that likelihood ratios require.

\paragraph{Broader detection strategies}
The reusable background model also motivates extensions beyond additive targets with an exact signature. The errors on San Diego lie where target and ground mix, which points to replacement models and to signatures that vary across pixels, and combining signature-directed and anomaly detection may help when target spectra depart from the assumed signature. The statistic can also be normalized locally, by an estimate of its local scale. In the conditionally Gaussian model of Corollary~1, the Rao test, this normalization, and smoothing differ only in how the threshold on the residual grows with the local variance: in proportion to it, as its square root, or in proportion to it with an added constant; which growth suits a range of amplitudes is open. Finally, at a matched level, the smoothed Rao and likelihood ratio tests can disagree only where the misalignment and nonlinearity, up to a constant, exceed the distance of the Rao statistic from its threshold, so the costlier likelihood ratio is needed only there.

\section{Conclusion}
We studied learned background scores as reusable inputs to classical detection tests. For weak additive targets, the Rao statistic needs the score only at the observation, and its local regret is bounded by the score error along the signature. Two additions carry it beyond this regime: conditioning the score on neighboring spectra mitigates the loss of power that context mixing induces, and the noise level regularizes the fit and tunes the test to a target amplitude, a tuning that persists under LRao training with input noise. For this tuning we decompose the regret, which vanishes in a conditionally Gaussian case, and give a label-free noise-level rule.

DARTS implements these ideas through conditional denoising score matching with a blind-spot convolutional encoder. At the selected noise level, its Rao test outperforms its plug-in GLRT for weaker targets and stays close otherwise, at a twentieth of the evaluation cost. DARTS attains the highest detection probability on three of the four scenes, by a wide margin on the weak Pavia University implants, and matches the best Gaussian and mixture detectors on the strong targets of San Diego. These findings support learning a flexible background model once and adapting its use to the signature, the statistic, and the target regime.

\section*{Acknowledgment}
The authors used Claude (Anthropic) to assist in drafting and revising the text, checking the derivations, and writing the experiment code. The authors verified all content and take full responsibility for it.

\bibliographystyle{IEEEtran}
\bibliography{refs}

\end{document}


\markboth{IEEE Transactions on Signal Processing}%
{From Diffusion Models to Score Tests: Target Detection under General Background Distributions}

\twocolumn[\begin{center}{\Large Supplementary Material\par}\vspace{1.5ex}%
{\normalsize Target Detection using Denoising Score Matching \par}\end{center}\vspace{2ex}]
\setcounter{section}{0}
\renewcommand{\thesection}{S\arabic{section}}

\setcounter{equation}{0}
\renewcommand{\theequation}{S\arabic{equation}}
\makeatletter\@ifundefined{theHequation}{}{\renewcommand{\theHequation}{S\arabic{equation}}}\makeatother
\makeatletter\@ifundefined{theHsection}{}{\renewcommand{\theHsection}{S\arabic{section}}}\makeatother

This supplement contains the proofs of the results stated in the paper. Section~\ref{supp:regret} proves Lemma~1, which bounds the local regret of the plug-in Rao test by the score error along the signature. Section~\ref{supp:loading} proves Proposition~1, on the effect of smoothing on the error of a score estimate fitted by DSM. Section~\ref{supp:amplitude} supports the analysis of Section~\mbox{IV-E}. It derives the threshold \textup{(24)} of the smoothed Rao test, relates the regret to the variance of this threshold, establishes \textup{(25)}, proves Lemma~2, and states and proves Corollary~\ref{cor:amplitude}.

The notation is that of the paper. The sections and equations of this supplement carry the prefix~S. All other section, equation, and reference numbers are those of the paper.

\section{Score Error and Local Regret}\label{supp:regret}

This section proves Lemma~1. We first recall the setting of Section~\mbox{IV-B}. The Rao test $\phi^\star$ thresholds the amplitude score $U=-\bt^\T\bs$, and the plug-in Rao test $\hat\phi$ thresholds $\hat U=-\bt^\T\shat$. Both thresholds are set under $p_0$, so the two tests have the same false-alarm probability $\PF$. The local regret of the plug-in test is the slope that it gives up relative to the Rao test,
\begin{equation}\label{eq:regret-difference}
  \Reg(\shat)=\E_0[\phi^\star U]-\E_0[\hat\phi\,U]
  =\E_0\bigl[(\phi^\star-\hat\phi)\,U\bigr].
\end{equation}
Lemma~1 bounds this quantity in terms of the score error $\be=\shat-\bs$.

\begin{IEEEproof}[Proof of Lemma~1]
The proof has four steps.

\emph{Step 1: a property of threshold rules.} Let $T$ be a statistic that is integrable under $p_0$, let $\phi_T$ be the threshold rule \textup{(5)} with threshold $\kappa$, and let $\phi$ be any decision rule with the same false-alarm probability. Then~[39, Sec.~3.6]
\begin{equation}\label{eq:exchange}
  \E_0[\phi_T T]-\E_0[\phi\,T]=\E_0\bigl[(\phi_T-\phi)(T-\kappa)\bigr]\ge0 .
\end{equation}
The equality holds because $\E_0[\phi_T-\phi]=0$, so the constant $\kappa$ can be subtracted. The inequality holds because the product inside the expectation is nonnegative everywhere: $\phi_T=1\ge\phi$ where $T>\kappa$, $\phi_T=0\le\phi$ where $T<\kappa$, and the product is zero where $T=\kappa$. Among the decision rules with a given false-alarm probability, the threshold rule on $T$ therefore maximizes $\E_0[\phi\,T]$.

\emph{Step 2: splitting the local regret.} The plug-in statistic differs from the amplitude score by the error along the signature,
\[
  U-\hat U=\bt^\T(\shat-\bs)=\bt^\T\be .
\]
Substituting $U=\hat U+\bt^\T\be$ in \eqref{eq:regret-difference} splits the local regret into two terms,
\begin{equation}\label{eq:regret-split}
  \Reg(\shat)=\E_0\bigl[(\phi^\star-\hat\phi)\,\hat U\bigr]
  +\E_0\bigl[(\phi^\star-\hat\phi)\,\bt^\T\be\bigr].
\end{equation}
The statistic $\hat U$ is integrable under $p_0$, because $U$ is integrable by (A2) and $F_{\bt}(\shat)<\infty$. Step~1 therefore applies with $T=\hat U$, whose threshold rule is $\hat\phi$, and with $\phi=\phi^\star$. It shows that the first term of \eqref{eq:regret-split} is nonpositive. The local regret is thus at most the second term.

\emph{Step 3: bounding the second term.} Since the two rules have the same false-alarm probability, $\E_0[\phi^\star-\hat\phi]=0$, and the mean of $\bt^\T\be$ can be subtracted:
\[
  \E_0\bigl[(\phi^\star-\hat\phi)\,\bt^\T\be\bigr]
  =\E_0\bigl[(\phi^\star-\hat\phi)\bigl(\bt^\T\be-\E_0[\bt^\T\be]\bigr)\bigr].
\]
By the Cauchy--Schwarz inequality, the right-hand side is at most
\[
  \Bigl(\E_0\bigl[(\phi^\star-\hat\phi)^2\bigr]\Bigr)^{1/2}\,\sd_0\bigl[\bt^\T\be\bigr].
\]
Decision rules take values in $[0,1]$, so
\[
  (\phi^\star-\hat\phi)^2\le|\phi^\star-\hat\phi|\le\phi^\star+\hat\phi,
  \qquad \E_0\bigl[\phi^\star+\hat\phi\bigr]=2\PF .
\]
Combining the three displays gives the first inequality of \textup{(18)},
\[
  \Reg(\shat)\le\sqrt{2\PF}\,\sd_0\bigl[\bt^\T\be\bigr].
\]

\emph{Step 4: the remaining inequalities.} A standard deviation is at most the root mean square, so $\sd_0[\bt^\T\be]\le\sqrt{F_{\bt}(\shat)}$. Finally, $(\bt^\T\be)^2\le\|\bt\|^2\|\be\|^2$ by the Cauchy--Schwarz inequality, so $F_{\bt}(\shat)\le\|\bt\|^2F(\shat)$.
\end{IEEEproof}

\section{Smoothing and the Score Error}\label{supp:loading}

This section proves Proposition~1. Parts~(a) and~(b) of the proposition concern the affine score estimate \textup{(20)} that DSM at level $\sigma$ fits to $n$ independent background samples $\bx_1,\dots,\bx_n$. By \textup{(21)}, this estimate is
\begin{equation}\label{eq:loaded-estimate}
  \shat_{\sigma,n}(\bx)=-\hat\bC^{-1}(\bx-\hat\bmu_n),
  \qquad \hat\bC=\hat\bC_n+\sigma^2\bI ,
\end{equation}
where $\hat\bmu_n$ is the sample mean and $\hat\bC_n$ is the sample covariance normalized by $n$. Part~(c) concerns the minimizer of the same objective over all functions, which is also denoted by $\shat_{\sigma,n}$. The mean-square error \textup{(17)} of either estimate is
\[
  F(\shat_{\sigma,n})=\E_0\bigl\|\shat_{\sigma,n}(\bx)-\bs(\bx)\bigr\|^2 ,
\]
where the expectation is over an observation $\bx\sim p_0$ that is independent of the samples. This error remains a function of the samples, over which $\E$ denotes expectation.

Parts~(a) and~(c) show that the error diverges as the noise level decreases to zero. Part~(b) shows that a small positive level lowers the expected error even when the estimate without smoothing is well defined. The three parts are proved in turn.

\subsection{Part (a): At Most as Many Samples as Dimensions}

\begin{IEEEproof}[Proof of Proposition~1(a)]
Let $n\le B$.

\emph{The error is finite for $\sigma>0$.} The estimate \eqref{eq:loaded-estimate} is affine, and its matrix $\hat\bC^{-1}$ is bounded because every eigenvalue of $\hat\bC$ is at least $\sigma^2$. Since $p_0$ has finite second moments and $\E_0\|\bs\|^2<\infty$ by (A2), the error $F(\shat_{\sigma,n})$ is finite.

\emph{The error diverges as $\sigma\to0$.} The sample covariance $\hat\bC_n$ has rank at most $n-1<B$, so there is a unit vector $\bu$ with $\hat\bC_n\bu=\mathbf0$. For this vector, $\hat\bC\bu=\sigma^2\bu$, and hence $\hat\bC^{-1}\bu=\sigma^{-2}\bu$. The component of the estimate along $\bu$ is therefore
\[
  \bu^\T\shat_{\sigma,n}(\bx)=-\frac{1}{\sigma^{2}}\,\bu^\T(\bx-\hat\bmu_n).
\]
Under $p_0$, its standard deviation is $\sigma^{-2}(\bu^\T\bC\bu)^{1/2}$, whereas the standard deviation of $\bu^\T\bs$ is at most $(\E_0\|\bs\|^2)^{1/2}$. The error is at least the mean-square error along $\bu$, a mean square is at least the variance, and the standard deviation of a difference is at least the difference of the standard deviations. For all sufficiently small $\sigma$, therefore,
\[
\begin{split}
  F(\shat_{\sigma,n})&\ge\E_0\bigl[(\bu^\T\shat_{\sigma,n}-\bu^\T\bs)^2\bigr]\\
  &\ge\Bigl(\sigma^{-2}(\bu^\T\bC\bu)^{1/2}-(\E_0\|\bs\|^2)^{1/2}\Bigr)^2 .
\end{split}
\]
Since $\bC$ is positive definite, $\bu^\T\bC\bu>0$, and the right-hand side diverges as $\sigma\to0$.
\end{IEEEproof}

\subsection{Part (b): Gaussian Background}

\begin{IEEEproof}[Proof of Proposition~1(b)]
Let $p_0=\Normal(\bmu,\bC)$ and $n\ge B+7$. The sample covariance $\hat\bC_n$ is then almost surely invertible, so the estimate without smoothing, $\shat_{0,n}$, is well defined. We show that the expected error decreases as $\sigma^2$ increases from zero.

\emph{Step 1: the error in closed form.} The Gaussian score is $\bs(\bx)=-\bC^{-1}(\bx-\bmu)$. With $\mathbf d=\hat\bmu_n-\bmu$ denoting the error of the sample mean,
\[
  \shat_{\sigma,n}(\bx)-\bs(\bx)=-(\hat\bC^{-1}-\bC^{-1})(\bx-\bmu)+\hat\bC^{-1}\mathbf d .
\]
The observation $\bx$ is independent of the samples, and $\bx-\bmu$ has zero mean and covariance $\bC$. The cross term therefore vanishes in the mean square, and
\begin{equation}\label{eq:loading-error}
\begin{split}
  F(\shat_{\sigma,n})={}&\operatorname{tr}\bigl[(\hat\bC^{-1}-\bC^{-1})\,\bC\,(\hat\bC^{-1}-\bC^{-1})\bigr]\\
  &+\mathbf d^\T\hat\bC^{-2}\mathbf d .
\end{split}
\end{equation}

\emph{Step 2: the derivative at $\sigma=0$.} We regard $F$ as a function of $\sigma^2$. Since $d\hat\bC^{-1}/d\sigma^2=-\hat\bC^{-2}$, differentiating \eqref{eq:loading-error} and setting $\sigma=0$ gives
\begin{equation}\label{eq:loading-derivative}
\begin{split}
  \frac{dF}{d\sigma^2}\Big|_{\sigma=0}={}&-2\operatorname{tr}\bigl[\hat\bC_n^{-3}\bC\bigr]+2\operatorname{tr}\bigl[\hat\bC_n^{-2}\bigr]\\
  &-2\,\mathbf d^\T\hat\bC_n^{-3}\mathbf d .
\end{split}
\end{equation}
The last term is nonpositive. It remains to show that the first two terms have a negative expectation, that is,
\begin{equation}\label{eq:loading-goal}
  \E\operatorname{tr}\bigl[\hat\bC_n^{-3}\bC\bigr]>\E\operatorname{tr}\bigl[\hat\bC_n^{-2}\bigr].
\end{equation}

\emph{Step 3: reduction to an identity covariance.} Write $\hat\bC_n=\bC^{1/2}\mathbf S\,\bC^{1/2}$, where $n\mathbf S$ has a Wishart distribution with $n-1$ degrees of freedom and identity scale, and let $\bA=\bC^{-1}$. Then
\[
\begin{aligned}
  \operatorname{tr}\bigl[\hat\bC_n^{-3}\bC\bigr]&=\operatorname{tr}\bigl[\bA\mathbf S^{-1}\bA\mathbf S^{-2}\bigr],\\
  \operatorname{tr}\bigl[\hat\bC_n^{-2}\bigr]&=\operatorname{tr}\bigl[\bA\mathbf S^{-1}\bA\mathbf S^{-1}\bigr],
\end{aligned}
\]
and \eqref{eq:loading-goal} is equivalent to
\begin{equation}\label{eq:loading-goal-white}
  \E\operatorname{tr}\bigl[\bA\mathbf S^{-1}\bA\,(\mathbf S^{-2}-\mathbf S^{-1})\bigr]>0 .
\end{equation}

\emph{Step 4: averaging over the eigenvectors.} Let $\mathbf S$ have eigenvalues $\lambda_i$ and orthonormal eigenvectors $\mathbf q_i$. Expanding the trace in this basis gives
\[
  \operatorname{tr}\bigl[\bA\mathbf S^{-1}\bA\,(\mathbf S^{-2}-\mathbf S^{-1})\bigr]
  =\sum_{i,j}\frac{(\mathbf q_i^\T\bA\mathbf q_j)^2}{\lambda_i}\Bigl(\frac{1}{\lambda_j^{2}}-\frac{1}{\lambda_j}\Bigr).
\]
The distribution of $\mathbf S$ is invariant under orthogonal transformations, so its eigenvectors are uniformly distributed and independent of its eigenvalues. The second moment of $\mathbf q_i^\T\bA\mathbf q_j$ therefore takes only two values,
\[
  a=\E(\mathbf q_i^\T\bA\mathbf q_i)^2,\qquad
  b=\E(\mathbf q_i^\T\bA\mathbf q_j)^2\quad(i\ne j).
\]
Taking the expectation of the sum and separating the terms with $i=j$ from those with $i\ne j$ gives
\begin{equation}\label{eq:loading-ab}
\begin{split}
  &\E\operatorname{tr}\bigl[\bA\mathbf S^{-1}\bA\,(\mathbf S^{-2}-\mathbf S^{-1})\bigr]\\
  &\quad=(a-b)\,\E\bigl[\operatorname{tr}\mathbf S^{-3}-\operatorname{tr}\mathbf S^{-2}\bigr]\\
  &\qquad+b\,\E\bigl[\operatorname{tr}\mathbf S^{-1}\bigl(\operatorname{tr}\mathbf S^{-2}-\operatorname{tr}\mathbf S^{-1}\bigr)\bigr].
\end{split}
\end{equation}

\emph{Step 5: bounds on the coefficients.} The coefficients satisfy $a>0$ and $0\le b\le a$. The first claim holds because $\bA$ is positive definite, and $b\ge0$ is immediate. For $b\le a$, let $\mathbf q_\pm=(\mathbf q_i\pm\mathbf q_j)/\sqrt2$ for $i\ne j$. These two vectors are orthonormal and jointly distributed as $(\mathbf q_i,\mathbf q_j)$, and
\[
  2\,\mathbf q_i^\T\bA\mathbf q_j=\mathbf q_+^\T\bA\mathbf q_+-\mathbf q_-^\T\bA\mathbf q_- .
\]
The left-hand side has second moment $4b$. Each quadratic form on the right has second moment $a$, so their difference has second moment at most $4a$, by the Cauchy--Schwarz inequality. Hence $b\le a$.

\emph{Step 6: signs of the two expectations.} Both expectations in \eqref{eq:loading-ab} are positive. Let
\[
  m_k=\frac1B\operatorname{tr}\mathbf S^{-k},\qquad k=1,2,3,
\]
be the mean of the $k$th powers of the inverse eigenvalues of $\mathbf S$. Three facts are used. First, $\E[\mathbf S^{-1}]=n\,\bI/(n-B-2)$, so $\E m_1>1$. Second, the power-mean inequality gives $m_2\ge m_1^2$ and $m_3\ge m_2^{3/2}$. Third, Jensen's inequality applies to the convex functions $x^2$ and $x^{3/2}$. Together,
\[
\begin{aligned}
  \E m_2&\ge\E m_1^2\ge(\E m_1)^2>1,\\
  \E m_3&\ge\E m_2^{3/2}\ge(\E m_2)^{3/2}>\E m_2,\\
  \E m_1^3&\ge(\E m_1^2)^{3/2}>\E m_1^2 .
\end{aligned}
\]
The first expectation in \eqref{eq:loading-ab} is
\[
  \E\bigl[\operatorname{tr}\mathbf S^{-3}-\operatorname{tr}\mathbf S^{-2}\bigr]=B\,(\E m_3-\E m_2)>0 .
\]
Since $m_2\ge m_1^2$, the second satisfies
\[
\begin{split}
  \E\bigl[\operatorname{tr}\mathbf S^{-1}\bigl(\operatorname{tr}\mathbf S^{-2}-\operatorname{tr}\mathbf S^{-1}\bigr)\bigr]
  &=B^2\,\E\bigl[m_1(m_2-m_1)\bigr]\\
  &\ge B^2\,\bigl(\E m_1^3-\E m_1^2\bigr)>0 .
\end{split}
\]
The moments involved are finite when $n-1>B+5$, which is the condition $n\ge B+7$. Since $a-b$ and $b$ are nonnegative and not both zero, the right-hand side of \eqref{eq:loading-ab} is positive. This proves \eqref{eq:loading-goal-white} and therefore \eqref{eq:loading-goal}.

\emph{Step 7: conclusion.} By Steps~2 to~6, the expectation of the derivative \eqref{eq:loading-derivative} is negative. For every $\sigma\ge0$, each term of the derivative of $F$ with respect to $\sigma^2$ is bounded in absolute value by the same term at $\sigma=0$, which is an integrable function of the samples. For the two trace terms, this follows from Step~6. For the third, the sample mean of Gaussian samples is independent of $\hat\bC_n$ and $\E[\mathbf d\mathbf d^\T]=\bC/n$, so $\E[\mathbf d^\T\hat\bC_n^{-3}\mathbf d]=n^{-1}\,\E\operatorname{tr}[\hat\bC_n^{-3}\bC]$, which is finite. The derivative of $\E[F(\shat_{\sigma,n})]$ at $\sigma=0$ is therefore the expectation of \eqref{eq:loading-derivative}. Since it is negative,
\[
  \E\bigl[F(\shat_{\sigma,n})\bigr]<\E\bigl[F(\shat_{0,n})\bigr]
\]
for all sufficiently small $\sigma>0$.
\end{IEEEproof}

\subsection{Part (c): Unrestricted Minimizer}

\begin{IEEEproof}[Proof of Proposition~1(c)]
With the expectation over the injected noise taken exactly, the minimizer of the empirical DSM objective over all functions is the score of the smoothed empirical distribution~[14],
\[
  \hat p_\sigma=\frac1n\sum_{i=1}^n\Normal(\bx_i,\sigma^2\bI).
\]
This score is
\[
  \shat_{\sigma,n}(\bx)=\frac{1}{\sigma^2}\Bigl(\sum_{i=1}^n w_i(\bx)\,\bx_i-\bx\Bigr),
\]
where the weights
\[
  w_i(\bx)=\frac{\exp\bigl(-\|\bx-\bx_i\|^2/(2\sigma^2)\bigr)}{\sum_{j=1}^n\exp\bigl(-\|\bx-\bx_j\|^2/(2\sigma^2)\bigr)}
\]
are positive and sum to one.

\emph{The error is finite for $\sigma>0$.} The weighted mean of the samples has norm at most $\max_i\|\bx_i\|$, so
\[
  \|\shat_{\sigma,n}(\bx)\|\le\frac{1}{\sigma^{2}}\Bigl(\|\bx\|+\max_i\|\bx_i\|\Bigr).
\]
Since $p_0$ has finite second moments and $\E_0\|\bs\|^2<\infty$, the error $F(\shat_{\sigma,n})$ is finite.

\emph{The error diverges as $\sigma\to0$.} The samples are almost surely distinct, because $p_0$ has a density. For almost every $\bx$, one sample is then strictly nearest to $\bx$ and differs from it. As $\sigma\to0$, the weights concentrate on this sample, so $\sigma^2\shat_{\sigma,n}(\bx)$ converges to the difference between this sample and $\bx$, which is nonzero. Hence $\|\shat_{\sigma,n}(\bx)\|\to\infty$, while $\bs(\bx)$ does not depend on $\sigma$, and
\[
  \bigl\|\shat_{\sigma,n}(\bx)-\bs(\bx)\bigr\|\to\infty
\]
for almost every $\bx$. By Fatou's lemma, $F(\shat_{\sigma,n})\to\infty$.
\end{IEEEproof}

\section{Smoothing and the Target Amplitude}\label{supp:amplitude}

This section supports Section~\mbox{IV-E}. Section~\ref{supp:amp-notation} fixes the notation, examines the sign of the local slope, and defines the two parts of the remainder $D_\sigma$. Section~\ref{supp:amp-averages} writes the statistic of the most powerful test and the smoothed Rao statistic as two averages of the amplitude score. Section~\ref{supp:amp-threshold} uses these averages to derive the threshold \textup{(24)}. Section~\ref{supp:amp-regret} relates the regret to the variance of the threshold and establishes \textup{(25)}. Section~\ref{supp:amp-lemma} proves Lemma~2. Section~\ref{supp:amp-gaussian} states and proves Corollary~\ref{cor:amplitude}, in which the scalar picture is exact, and shows that the offset $\delta_\sigma$ increases with $\sigma$ in its setting.

The derivations are written for a background density $p_0$. With neighboring spectra $\br$, they hold conditionally on $\br$: the density, its score, and the amplitude score become $p_0(\cdot\mid\br)$, $\bs(\cdot\mid\br)$, and $U(\cdot\mid\br)$, and the expectations are taken jointly over $\bx$ and $\br$.

\subsection{Notation, Local Slope, and Remainder}\label{supp:amp-notation}

Fix an amplitude $\theta>0$ and a noise level $\sigma\ge0$, and let $\bx$ be the observation at which the tests are evaluated.

\emph{Quantities defined in the paper.} As in Section~\mbox{IV-E}, $\bt_\parallel$ is the projection of $\bt$ on $\bJ\bt$, and $\omega=\|\bt_\parallel\|^2/\|\bt\|^2$ is the alignment factor. The offset that smoothing supplies and the offset that the amplitude requires are
\[
  \delta_\sigma=\kappa_\sigma\sigma^2,\qquad
  \delta_\theta=\tfrac12\,\omega\,\theta\,\|\bt\|^2 ,
\]
where $\kappa_\sigma$ is the threshold of the smoothed Rao test.

\emph{Local form of the amplitude score.} Let $\bt_\perp=\bt-\bt_\parallel$ be the component of $\bt$ orthogonal to $\bJ\bt$. We write the amplitude score as
\begin{equation}\label{eq:near-affine}
  U(\bz)=\beta\,\bt_\parallel^\T\bz+g(\bz),
\end{equation}
where $\beta$ is the local slope of Section~\mbox{IV-E} and the function $g$ collects what the linear term leaves out. The local slope may vary with $\bx$ and $\br$, but it does not depend on $\bz$. Since $g$ is defined by \eqref{eq:near-affine}, the decomposition is exact for every value of $\beta$.

When $U$ is differentiable at $\bx$, we take $\beta$ to be the slope of $U$ at $\bx$ along $\bt_\parallel$,
\begin{equation}\label{eq:beta}
  \beta=\frac{\bt_\parallel^\T\nabla U(\bx)}{\|\bt_\parallel\|^2}.
\end{equation}
With this choice, the function $g$ has no slope along $\bt_\parallel$ at $\bx$, since
\[
  \bt_\parallel^\T\nabla g(\bx)=\bt_\parallel^\T\nabla U(\bx)-\beta\,\|\bt_\parallel\|^2=0 .
\]
It then carries the slope of $U$ in the other directions and the curvature of $U$.

\emph{Sign of the local slope.} Section~\mbox{IV-E} takes $\beta>0$. Whether the slope \eqref{eq:beta} is positive depends on the background, as three examples show.

For a Gaussian background $\Normal(\bmu,\bC)$, the amplitude score is $U(\bx)=\bt^\T\bC^{-1}(\bx-\bmu)$, and $\bJ=\bC^{-1}$. The projection $\bt_\parallel$ is then a positive multiple of $\bC^{-1}\bt$, and
\[
  \beta=\frac{\|\bC^{-1}\bt\|^2}{\bt^\T\bC^{-1}\bt}>0
\]
at every observation.

In compound-Gaussian clutter with texture known from the neighbors, the background given the neighboring spectra is $\Normal(\bmu(\br),\tau(\br)\,\bC)$, with a texture $\tau(\br)>0$ and a common matrix $\bC$. Then $\bJ=\E[1/\tau(\br)]\,\bC^{-1}$, and the same computation gives
\[
  \beta=\frac{\|\bC^{-1}\bt\|^2}{\tau(\br)\,\bt^\T\bC^{-1}\bt}>0 .
\]
The slope is positive, and it varies with the texture.

Suppose instead that the texture is not observed, that the mean $\bmu$ is common, and that the texture has an inverse-gamma distribution with shape and scale $\nu/2$. The background is then a Student-$t$ distribution with $\nu$ degrees of freedom, whose score is
\[
  \bs(\bx)=-\frac{(\nu+B)\,\bC^{-1}(\bx-\bmu)}{\nu+q(\bx)},
\]
where $q(\bx)=(\bx-\bmu)^\T\bC^{-1}(\bx-\bmu)$. Its Fisher information matrix is proportional to $\bC^{-1}$, so $\bt_\parallel$ is again a positive multiple of $\bC^{-1}\bt$. At the observations on the line through $\bmu$ with direction $\bC^{-1}\bt$, the slope \eqref{eq:beta} has the sign of $\nu-q(\bx)$. It is therefore negative wherever $q(\bx)>\nu$ on this line. In this example, the slope is positive when the texture is known from the neighboring spectra and can be negative when the texture is not known.

\emph{Two distributions.} Two random vectors enter the analysis. The first, $\bv$, is uniformly distributed on the segment from $\bx-\theta\bt$ to $\bx$. The second is a background observation $\bz\sim p_0$, considered together with independent noise $\beps\sim\Normal(\mathbf0,\bI)$. Throughout, $\E[\,\cdot\mid\bx]$ denotes expectation over $\bz$ given $\bz+\sigma\beps=\bx$.

\emph{Misalignment and nonlinearity.} The remainder of \textup{(24)} is the sum
\[
  D_\sigma=A_\sigma+N_\sigma
\]
of the misalignment and the nonlinearity,
\begin{align}
  A_\sigma&=\beta\,\sigma^2\,\bt_\perp^\T\bs_\sigma(\bx),\label{eq:misalignment}\\
  N_\sigma&=\E[g(\bv)]-\E[g(\bz)\mid\bx].\label{eq:nonlinearity}
\end{align}
The misalignment is due to the component of $\bt$ orthogonal to $\bJ\bt$. It vanishes when $\bt$ is parallel to $\bJ\bt$, and when $\sigma=0$. The nonlinearity is the difference between the means of $g$ under the two distributions. It vanishes when $g$ is constant, that is, when $U$ is affine with gradient $\beta\,\bt_\parallel$. We also write
\[
  M_\sigma=\beta\,(\delta_\sigma-\delta_\theta)
\]
for the amplitude mismatch, so that \textup{(24)} reads $\tilde\kappa_\sigma=\kappa_\sigma+M_\sigma+A_\sigma+N_\sigma$.

\emph{Likelihood ratio.} Let
\[
  T=\frac{\ell(\theta;\bx)}{\theta},\qquad L=\exp(\theta\,T).
\]
The statistic $T$ is that of the most powerful test at $\theta$. By \textup{(27)}, $L$ is the likelihood ratio of $(\bx,\br)$ for the amplitude $\theta$. The detection probability at $\theta$ of a decision rule $\phi$ is therefore $\E_0[\phi\,L]$.

\emph{Mean gradient.} Section~\mbox{IV-E} uses the identity $\E_0[\nabla U]=\bJ\bt$ to choose the direction $\bt_\parallel$. The identity holds when $\nabla U$ is bounded. By (A2), $\E_0|U|<\infty$ and $\E_0\|U\bs\|<\infty$. Since
\[
  p_0\nabla U=\nabla(p_0U)-p_0U\bs ,
\]
integrating against smooth, compactly supported cutoffs and letting their support expand gives
\[
  \E_0[\nabla U]=-\E_0[U\bs]=\E_0[\bs\bs^\T]\,\bt=\bJ\bt .
\]
The derivations below do not use this identity.

\subsection{Two Averages of the Amplitude Score}\label{supp:amp-averages}

The statistic $T$ of the most powerful test and the smoothed Rao statistic $U_\sigma(\bx)$ are both averages of the amplitude score:
\begin{equation}\label{eq:two-laws}
  T=\E[U(\bv)],\qquad
  U_\sigma(\bx)=\E[U(\bz)\mid\bx].
\end{equation}
The statistic of the most powerful test averages $U$ uniformly over the segment from $\bx-\theta\bt$ to $\bx$. The smoothed Rao statistic averages $U$ over the background observations that the noise could have moved to $\bx$.

\emph{First identity.} The integrand of \textup{(11)} is $U(\bx-u\bt)$. Dividing \textup{(11)} by $\theta$ gives
\[
  T=\frac1\theta\int_0^\theta U(\bx-u\bt)\,du ,
\]
which is the mean of $U$ under the uniform distribution on the segment.

\emph{Second identity.} Let $\gamma_\sigma$ be the density of $\Normal(\mathbf0,\sigma^2\bI)$, so that $p_\sigma=p_0*\gamma_\sigma$. By (A2), $\nabla p_0=p_0\bs$ is integrable, so the gradient of the convolution is the convolution of $\nabla p_0$ with $\gamma_\sigma$:
\[
  \nabla p_\sigma(\bx)=\int\bs(\bz)\,p_0(\bz)\,\gamma_\sigma(\bx-\bz)\,d\bz .
\]
Dividing by $p_\sigma(\bx)$ gives
\[
  \bs_\sigma(\bx)=
  \frac{\int\bs(\bz)\,p_0(\bz)\,\gamma_\sigma(\bx-\bz)\,d\bz}{p_\sigma(\bx)}
  =\E[\bs(\bz)\mid\bx],
\]
because $p_0(\bz)\gamma_\sigma(\bx-\bz)/p_\sigma(\bx)$ is the conditional density of $\bz$ given $\bz+\sigma\beps=\bx$. Multiplying by $-\bt^\T$ gives the second identity of \eqref{eq:two-laws}.

The expectations of $g$ in \eqref{eq:nonlinearity} are finite. Indeed, $U$ is continuous, $\E_0|U|<\infty$, and $\gamma_\sigma$ is bounded. Moreover, $\|\bz\|\,\gamma_\sigma(\bx-\bz)$ is bounded in $\bz$, so that $\E[\|\bz\|\mid\bx]<\infty$.

\subsection{Threshold of the Smoothed Rao Test}\label{supp:amp-threshold}

We now express $T$ through $U_\sigma(\bx)$. Substituting \eqref{eq:near-affine} in the two averages \eqref{eq:two-laws} and subtracting gives
\[
  T-U_\sigma(\bx)=\beta\,\bt_\parallel^\T\bigl(\E[\bv]-\E[\bz\mid\bx]\bigr)+N_\sigma .
\]
The mean of $\bv$ is the midpoint of the segment, and the mean of $\bz$ given $\bx$ follows from Tweedie's formula \textup{(15)}:
\[
  \E[\bv]=\bx-\frac{\theta}{2}\,\bt,\qquad
  \E[\bz\mid\bx]=\bx+\sigma^2\bs_\sigma(\bx).
\]
Therefore
\begin{equation}\label{eq:amp-difference}
  T-U_\sigma(\bx)
  =-\beta\,\bt_\parallel^\T\Bigl(\frac{\theta}{2}\,\bt+\sigma^2\bs_\sigma(\bx)\Bigr)+N_\sigma .
\end{equation}
Two identities simplify the right-hand side. First, $\bt_\parallel$ is an orthogonal projection of $\bt$, so
\[
  \bt_\parallel^\T\bt=\|\bt_\parallel\|^2=\omega\,\|\bt\|^2,
  \qquad\text{and hence}\qquad
  \beta\,\bt_\parallel^\T\,\frac{\theta}{2}\,\bt=\beta\,\delta_\theta .
\]
Second, $\bt_\parallel=\bt-\bt_\perp$ and $U_\sigma=-\bt^\T\bs_\sigma$, so
\[
  -\bt_\parallel^\T\bs_\sigma(\bx)=U_\sigma(\bx)+\bt_\perp^\T\bs_\sigma(\bx),
\]
Multiplying by $\beta\sigma^2$ and using \eqref{eq:misalignment} gives
\[
  -\beta\sigma^2\,\bt_\parallel^\T\bs_\sigma(\bx)=\beta\sigma^2\,U_\sigma(\bx)+A_\sigma .
\]
Substituting both identities in \eqref{eq:amp-difference} gives
\begin{equation}\label{eq:amp-exact}
  T=(1+\beta\sigma^2)\,U_\sigma(\bx)-\beta\,\delta_\theta+A_\sigma+N_\sigma .
\end{equation}
This identity is exact for every value of $\beta$.

The smoothed Rao test decides $H_1$ when $U_\sigma(\bx)>\kappa_\sigma$. Section~\mbox{IV-E} takes $\beta>0$, so $1+\beta\sigma^2>0$ at every observation. This is the only step that uses the sign of $\beta$. Multiplying both sides of the inequality by $1+\beta\sigma^2$ and using \eqref{eq:amp-exact}, the test decides $H_1$ exactly when $T>\tilde\kappa_\sigma$, where
\begin{equation}\label{eq:tau}
\begin{split}
  \tilde\kappa_\sigma&=(1+\beta\sigma^2)\,\kappa_\sigma-\beta\,\delta_\theta+A_\sigma+N_\sigma\\
  &=\kappa_\sigma+\beta\,(\delta_\sigma-\delta_\theta)+A_\sigma+N_\sigma\\
  &=\kappa_\sigma+M_\sigma+A_\sigma+N_\sigma .
\end{split}
\end{equation}
The second line uses $\delta_\sigma=\kappa_\sigma\sigma^2$. The result \eqref{eq:tau} is the threshold \textup{(24)}, with $D_\sigma=A_\sigma+N_\sigma$. The smoothed Rao test is thus a test on the statistic $T$ of the most powerful test, with a threshold that varies with the observation. The most powerful test compares $T$ with a constant.

For $\sigma=0$, the same computation with $\bz=\bx$ gives
\[
  A_0=0,\qquad N_0=\E[g(\bv)]-g(\bx),
\]
so that $D_0=N_0$.

\subsection{Regret and Threshold Variance}\label{supp:amp-regret}

Section~\mbox{IV-E} states that the regret is approximately proportional to the variance of the threshold on the decision boundary. This section makes the statement precise and then establishes \textup{(25)}.

\emph{Exact regret.} Let $\kappa^\ast$ be the threshold of the most powerful test on $T$, and let $L^\ast=\exp(\theta\kappa^\ast)$. Consider a test
\[
  \phi=\ind\{T>\tilde\kappa\}
\]
with the same false-alarm probability, where the threshold $\tilde\kappa$ may depend on the observation. Its regret, the loss in detection probability relative to the most powerful test, is
\begin{equation}\label{eq:regret-exact}
\begin{split}
  &\E_0\bigl[(\ind\{T>\kappa^\ast\}-\phi)\,L\bigr]\\
  &\quad=\E_0\bigl[(\ind\{T>\kappa^\ast\}-\phi)(L-L^\ast)\bigr]\\
  &\quad=\E_0\bigl[|L-L^\ast|\,\ind_{\mathcal B}\bigr],
\end{split}
\end{equation}
where $\mathcal B$ is the event that $T$ lies between $\kappa^\ast$ and $\tilde\kappa$. The first equality holds because the two tests have the same false-alarm probability, as in \eqref{eq:exchange} with $L$ and $L^\ast$ in place of $T$ and $\kappa$. The second holds because the two tests disagree only on $\mathcal B$, where their difference has the sign of $L-L^\ast$. The regret is therefore collected only from the observations whose statistic falls between the two thresholds.

\emph{Small threshold variation.} Let
\[
  \tilde\kappa=\kappa^\ast+\varepsilon\,(h-m_\varepsilon),
\]
where $h$ is a bounded function of the observation, $\varepsilon>0$ sets the size of the variation, and the constant $m_\varepsilon$ sets the false-alarm probability to $\PF$. Suppose that, under $H_0$, the density $f_0$ of $T$ is continuous and positive at $\kappa^\ast$, and the conditional distribution of $h$ given $T=t$ is continuous in $t$ at $\kappa^\ast$. Let $\E_b$ and $\Var_b$ denote the mean and the variance under this conditional distribution at $t=\kappa^\ast$, that is, under $H_0$ on the decision boundary of the most powerful test.

Substitute $T=\kappa^\ast+\varepsilon u$ in the false-alarm constraint and in \eqref{eq:regret-exact}, and let $\varepsilon\to0$. On $\mathcal B$, the variable $u$ lies between $0$ and $h-m_\varepsilon$, and $|L-L^\ast|=\theta L^\ast\varepsilon|u|\,(1+O(\varepsilon))$, because $u$ is bounded. By dominated convergence, $m_\varepsilon\to\E_b[h]$ and
\[
  \frac{1}{\varepsilon^{2}}\,\E_0\bigl[|L-L^\ast|\,\ind_{\mathcal B}\bigr]
  \;\to\;\theta L^\ast f_0(\kappa^\ast)\,\E_b\!\int_0^{|h-\E_b[h]|}\!u\,du .
\]
The integral equals $\tfrac12(h-\E_b[h])^2$, so the regret is
\begin{equation}\label{eq:regret-variance}
  \tfrac12\,\varepsilon^2\,\theta\,L^\ast f_0(\kappa^\ast)\,\Var_b[h]+o(\varepsilon^2).
\end{equation}
The factor $L^\ast f_0(\kappa^\ast)$ is the density of $T$ at $\kappa^\ast$ under the amplitude $\theta$.

\emph{Smoothed Rao test.} For the smoothed Rao test, $\tilde\kappa=\tilde\kappa_\sigma$. By \eqref{eq:tau}, the part of the threshold that varies with the observation is $\varepsilon h=M_\sigma+D_\sigma$, and $\Var_b[\tilde\kappa_\sigma]=\Var_b[M_\sigma+D_\sigma]$. When the threshold varies little, \eqref{eq:regret-variance} gives the approximate regret
\[
  \tfrac12\,\theta\,L^\ast f_0(\kappa^\ast)\,\Var_b[\tilde\kappa_\sigma].
\]
The factor in front of the variance does not depend on $\sigma$. In this sense, the regret is approximately proportional to the threshold variance.

\emph{Threshold variance \textup{(25)}.} The offsets $\delta_\sigma$ and $\delta_\theta$ are constants, so
\[
  \Var_b[M_\sigma]=(\delta_\sigma-\delta_\theta)^2\,\Var_b[\beta].
\]
Suppose that $\beta$ and $D_\sigma$ have finite variances on the decision boundary. If $D_\sigma$ is uncorrelated with $\beta$ there, the variances add,
\[
  \Var_b[\tilde\kappa_\sigma]=\Var_b[\beta]\,(\delta_\sigma-\delta_\theta)^2+\Var_b[D_\sigma],
\]
which is \textup{(25)}.

\subsection{Amplitude Tuning}\label{supp:amp-lemma}

Lemma~2 concerns the minimizers of the threshold variance \textup{(25)} over the noise level $\sigma\ge0$. Its three parts follow from comparing the variance at two levels.

\emph{Assumptions.} The lemma makes four assumptions. They are required at every noise level and at every amplitude that the lemma considers.
\begin{enumerate}
\item[(i)] On the decision boundary, the local slope has a finite and nonzero variance, the remainder has a finite variance, and the two are uncorrelated:
\[
  0<\Var_b[\beta]<\infty,\qquad \Var_b[D_\sigma]<\infty .
\]
The threshold variance is then finite and has the form \textup{(25)}, and the ratio $c_\theta(\sigma)=\Var_b[D_\sigma]/\Var_b[\beta]$ is well defined.
\item[(ii)] The offset $\delta_\sigma$ increases strictly with $\sigma$.
\item[(iii)] The ratio $c_\theta(\sigma)$ is differentiable and nondecreasing in $\sigma$, and its derivative with respect to $\sigma$ does not increase with $\theta$.
\item[(iv)] The threshold variance has a minimizer over $\sigma\ge0$.
\end{enumerate}
The level $\sigma^\ast_\theta$ denotes any such minimizer. The lemma does not require the minimizer to be unique.

\emph{Scope.} The level $\sigma^\ast_\theta$ minimizes the threshold variance. It is not defined through the detection probability. By \eqref{eq:regret-variance}, the regret is approximately proportional to the threshold variance when the threshold varies little. The lemma does not by itself locate the level with the smallest regret, that is, the level that maximizes the detection probability, which Experiments~3 and~4 of the paper examine directly. Like Section~\mbox{IV-E}, the lemma takes the local slope $\beta$ to be positive, which Section~\ref{supp:amp-threshold} uses to write the smoothed Rao test as a threshold test on $T$.

\begin{IEEEproof}[Proof of Lemma~2]
Write $V_\theta(\sigma)=\Var_b[\tilde\kappa_\sigma]$ for the threshold variance at the amplitude $\theta$. By assumption~(i), $0<\Var_b[\beta]<\infty$ and \textup{(25)} holds, so
\begin{equation}\label{eq:V-normalized}
  \frac{V_\theta(\sigma)}{\Var_b[\beta]}=(\delta_\sigma-\delta_\theta)^2+c_\theta(\sigma).
\end{equation}
The proof uses three properties of the terms on the right-hand side.
\begin{enumerate}
\item[(P1)] The offset $\delta_\theta=\tfrac12\omega\theta\|\bt\|^2$ increases strictly and without bound as $\theta$ grows.
\item[(P2)] The offset $\delta_\sigma=\kappa_\sigma\sigma^2$ is zero at $\sigma=0$ and, by assumption~(ii), increases strictly with $\sigma$. In particular, $\delta_\sigma>0$ for $\sigma>0$.
\item[(P3)] By assumption~(iii), for $\sigma<\sigma'$ the increment
\[
  c_\theta(\sigma')-c_\theta(\sigma)=\int_\sigma^{\sigma'}\frac{\partial c_\theta(s)}{\partial s}\,ds
\]
is nonnegative and does not increase with $\theta$.
\end{enumerate}

\emph{Part~(a).} Fix $\sigma>0$. By \eqref{eq:V-normalized}, $V_\theta(\sigma)<V_\theta(0)$ if and only if
\[
  (\delta_\sigma-\delta_\theta)^2+c_\theta(\sigma)<\delta_\theta^2+c_\theta(0).
\]
Expanding the square and dividing by $\delta_\sigma>0$ gives the equivalent condition
\[
  2\,\delta_\theta>\delta_\sigma+\frac{c_\theta(\sigma)-c_\theta(0)}{\delta_\sigma}.
\]
By (P1), the left-hand side grows without bound with $\theta$. By (P3), the right-hand side does not increase with $\theta$. The condition therefore holds for all sufficiently large $\theta$. For these amplitudes, $\sigma=0$ does not minimize $V_\theta$, and every minimizer satisfies $\sigma^\ast_\theta>0$.

\emph{Part~(b).} By (P2), at most one level satisfies $\delta_\sigma=\delta_\theta$, so the matched level is unique when it exists. If no level is matched, we set $\bar\sigma_\theta=\infty$, and there is nothing to prove. Otherwise, $\delta_{\bar\sigma_\theta}=\delta_\theta$, and the first term of \eqref{eq:V-normalized} vanishes at $\bar\sigma_\theta$. For $\sigma>\bar\sigma_\theta$, (P2) gives $\delta_\sigma>\delta_\theta$, so the first term is positive, and (P3) gives $c_\theta(\sigma)\ge c_\theta(\bar\sigma_\theta)$. Hence
\[
  V_\theta(\sigma)>V_\theta(\bar\sigma_\theta)\qquad\text{for every }\sigma>\bar\sigma_\theta .
\]
No level above the matched level minimizes $V_\theta$, and $\sigma^\ast_\theta\le\bar\sigma_\theta$.

\emph{Part~(c).} For $\sigma<\sigma'$, \eqref{eq:V-normalized} gives
\begin{equation}\label{eq:V-difference}
\begin{split}
  \frac{V_\theta(\sigma')-V_\theta(\sigma)}{\Var_b[\beta]}
  ={}&(\delta_{\sigma'}-\delta_\sigma)(\delta_{\sigma'}+\delta_\sigma-2\delta_\theta)\\
  &+c_\theta(\sigma')-c_\theta(\sigma).
\end{split}
\end{equation}
The right-hand side decreases strictly as $\theta$ grows. Indeed, $\delta_{\sigma'}-\delta_\sigma>0$ by (P2), $\delta_\theta$ increases strictly by (P1), and the increment of $c_\theta$ does not increase by (P3).

Now let $\theta<\theta'$, and let $\sigma'=\sigma^\ast_\theta$ be a minimizer at $\theta$. For every $\sigma<\sigma'$, the left-hand side of \eqref{eq:V-difference} is nonpositive at $\theta$, because $\sigma'$ minimizes $V_\theta$. It is therefore negative at $\theta'$, that is,
\[
  V_{\theta'}(\sigma')<V_{\theta'}(\sigma)\qquad\text{for every }\sigma<\sigma' .
\]
No level below $\sigma'$ minimizes $V_{\theta'}$, and hence $\sigma^\ast_{\theta'}\ge\sigma'=\sigma^\ast_\theta$.
\end{IEEEproof}

\subsection{Conditionally Gaussian Background}\label{supp:amp-gaussian}

Section~\mbox{IV-E} states that the scalar picture is exact when the background is Gaussian given the neighboring spectra and $\bt$ is an eigenvector of each conditional covariance matrix. The following corollary makes this precise.

\begin{corollary}[Conditionally Gaussian background]\label{cor:amplitude}
Suppose that every $p_0(\cdot\mid\br)$ is Gaussian and that $\bt$ is an eigenvector of its covariance matrix, with eigenvalue $\lambda(\br)$. For $\sigma>0$ and $\kappa>0$, let
\[
  \theta=\frac{2\kappa\sigma^2}{\|\bt\|^2},
\]
the amplitude matched by \textup{(26)} with $\omega=1$.
\begin{enumerate}
\item[(a)] The test $U_\sigma(\bx\mid\br)>\kappa$ is the most powerful test for $\theta$ among the tests based on $(\bx,\br)$ with its false-alarm probability.
\item[(b)] If $\lambda(\br)$ is not almost surely constant, this test is most powerful at no other positive amplitude, and the conditional Rao test is most powerful at no positive amplitude.
\end{enumerate}
\end{corollary}

\begin{IEEEproof}[Proof of Corollary~\ref{cor:amplitude}]
Fix $\br$, and let $\bmu(\br)$ and $\bC(\br)$ be the mean and the covariance matrix of $p_0(\cdot\mid\br)$. Let
\[
  \zeta=\bt^\T\bigl(\bx-\bmu(\br)\bigr)
\]
be the residual along the signature. The smoothed Rao test, the conditional Rao test, and the likelihood ratio test are expressed below as thresholds on $\zeta$.

\emph{Step 1: the likelihood ratio test.} Since $\bC(\br)\bt=\lambda(\br)\bt$, the conditional log-likelihood ratio for an amplitude $\theta'>0$ is
\[
  \log\frac{p_0(\bx-\theta'\bt\mid\br)}{p_0(\bx\mid\br)}
  =\frac{\theta'\zeta}{\lambda(\br)}-\frac{\theta'^2\,\|\bt\|^2}{2\lambda(\br)} .
\]
By \textup{(27)}, it is also the log-likelihood ratio of $(\bx,\br)$. The likelihood ratio test for $\theta'$, with threshold $\eta$ on the log-likelihood ratio, therefore decides $H_1$ when
\begin{equation}\label{eq:lr-zeta}
  \zeta>\frac{\eta}{\theta'}\,\lambda(\br)+\frac{\theta'\,\|\bt\|^2}{2}.
\end{equation}

\emph{Step 2: the smoothed Rao test and part~(a).} The smoothed density $p_\sigma(\cdot\mid\br)$ is Gaussian with covariance matrix $\bC(\br)+\sigma^2\bI$, of which $\bt$ is an eigenvector with eigenvalue $\lambda(\br)+\sigma^2$. Hence
\[
  U_\sigma(\bx\mid\br)=\frac{\zeta}{\lambda(\br)+\sigma^2},
\]
and the smoothed Rao test decides $H_1$ when
\begin{equation}\label{eq:smoothed-zeta}
  \zeta>\kappa\,\lambda(\br)+\kappa\,\sigma^2 .
\end{equation}
This is \eqref{eq:lr-zeta} with $\theta'=\theta$ and $\eta=\theta\kappa$, since $\theta\|\bt\|^2/2=\kappa\sigma^2$. The smoothed Rao test is thus a likelihood ratio test for $\theta$, and part~(a) follows from the Neyman--Pearson lemma.

\emph{Step 3: the conditional Rao test and part~(b).} The conditional Rao test thresholds $U(\bx\mid\br)=\zeta/\lambda(\br)$. With $\kappa_0$ denoting its threshold, it decides $H_1$ when
\begin{equation}\label{eq:rao-zeta}
  \zeta>\kappa_0\,\lambda(\br).
\end{equation}
Suppose that the smoothed Rao test or the conditional Rao test is most powerful for an amplitude $\theta'>0$. The likelihood ratio has a continuous distribution, so by the Neyman--Pearson lemma the test is almost surely a likelihood ratio test for $\theta'$. Its threshold on $\zeta$ then equals the right-hand side of \eqref{eq:lr-zeta}, for some $\eta$ and almost every $\br$. Both thresholds are affine in $\lambda(\br)$, and $\lambda(\br)$ is not almost surely constant, so their constant terms agree. For the smoothed Rao test \eqref{eq:smoothed-zeta}, this gives
\[
  \kappa\,\sigma^2=\frac{\theta'\,\|\bt\|^2}{2},\qquad\text{that is,}\qquad\theta'=\theta .
\]
For the conditional Rao test \eqref{eq:rao-zeta}, it gives $\theta'=0$, which contradicts $\theta'>0$.
\end{IEEEproof}

\emph{Relation to the general threshold.} The corollary is the case of Section~\ref{supp:amp-threshold} in which the remainder vanishes. The conditional amplitude score is
\[
  U(\bz\mid\br)=\frac{\bt^\T\bigl(\bz-\bmu(\br)\bigr)}{\lambda(\br)},
\]
which is affine in $\bz$ with gradient $\bt/\lambda(\br)$. The matrix $\bJ$ is the mean of $\bC(\br)^{-1}$, so $\bJ\bt$ is parallel to $\bt$. Hence $\bt_\parallel=\bt$ and $\omega=1$, and \eqref{eq:near-affine} holds with $\beta=1/\lambda(\br)$ and a function $g$ that is constant in $\bz$. Both $A_\sigma$ and $N_\sigma$ vanish, and \eqref{eq:tau} reduces to
\[
  \tilde\kappa_\sigma=\kappa_\sigma+\frac{\delta_\sigma-\delta_\theta}{\lambda(\br)} .
\]
At the matched level, $\delta_\sigma=\delta_\theta$ and the threshold is constant, in agreement with part~(a).

\emph{Monotonicity of the offset.} Assumption~(ii) of Lemma~2 requires the offset $\delta_\sigma=\kappa_\sigma\sigma^2$ to increase strictly with $\sigma$, where $\kappa_\sigma$ is the threshold of the smoothed Rao test at the false-alarm probability $\PF$. In the setting of the corollary, this holds when $\PF<1/2$.

Under $H_0$ and given $\br$, the residual $\zeta$ is Gaussian with zero mean and variance $\lambda(\br)\|\bt\|^2$. By \eqref{eq:smoothed-zeta}, the smoothed Rao test decides $H_1$ when
\[
  \zeta>\kappa_\sigma\,\lambda(\br)+\delta_\sigma .
\]
First, $\kappa_\sigma>0$. Otherwise the threshold on $\zeta$ would be nonpositive for every $\br$, and the false-alarm probability would be at least $1/2$. Hence $\delta_\sigma>0$ for $\sigma>0$, whereas $\delta_\sigma=0$ at $\sigma=0$. Second, let $0<\sigma<\sigma'$ and suppose that $\delta_{\sigma'}\le\delta_\sigma$. Then
\[
  \kappa_{\sigma'}=\frac{\delta_{\sigma'}}{\sigma'^2}<\frac{\delta_\sigma}{\sigma^2}=\kappa_\sigma ,
\]
so the threshold on $\zeta$ at the level $\sigma'$ is below the threshold at the level $\sigma$ for every $\br$. Since $\zeta$ has a positive density given $\br$, the false-alarm probability at $\sigma'$ would exceed that at $\sigma$, whereas both equal $\PF$. Therefore $\delta_{\sigma'}>\delta_\sigma$, and $\delta_\sigma$ increases strictly with $\sigma$.